\documentclass[twocolumn]{openjournal} 

\usepackage[T1]{fontenc}
\usepackage{ae,aecompl}

\usepackage{booktabs} 
\usepackage{graphicx}	
\usepackage{amsmath}	
\usepackage{amssymb}	
\usepackage{fancyvrb}
\usepackage{etoolbox}
\makeatletter
\patchcmd{\@verbatim}
{\verbatim@font}
{\verbatim@font}
{}{}
\makeatother
\usepackage{natbib}

\usepackage{hyperref}
\hypersetup{
	colorlinks=true,
	urlcolor=blue,    
	linkcolor=black,  
	citecolor=blue,   
}

\defcitealias{Pittordis_2018}{PS18}
\defcitealias{Pittordis_2019}{PS19}
\defcitealias{Pittordis_2023}{PS23}
\defcitealias{Pittordis_2025}{PSS25}
\defcitealias{Badry_2021}{ERH}
\defcitealias{Banik_2018_Centauri}{BZ18}
\defcitealias{Manchanda_2023}{MSP23}
\defcitealias{Hernandez_2023}{H23}

\renewcommand\today{2026 Dec 1}   

\newcommand{\draftdate}{Submitted to Open Journal of Astrophysics - 2026 Dec 1} 
\newcommand{\kms} {{\rm \, km \, s^{-1} }}
\newcommand{\ms} {{\rm \, m \, s^{-1} }}
\newcommand{\GAIA} {{\em Gaia\ }}
\newcommand{\au} {\, {\rm AU}}   
\newcommand{\kau} {\, {\rm kAU}} 
\newcommand{\msun} {\,M_\odot} 
\newcommand{\muasy} {\, \mu{\rm as} \, {\rm yr}^{-1} }
\newcommand{\muas} {\, \mu{\rm as}}

\newcommand{\msecsq}{\, {\rm m \, s^{-2}}}

\newcommand{\dvp}{\Delta v_{\rm p} } 
 
\newcommand{\vtilde}{\tilde{v}} 
 
\newcommand{\rp} {r_{\rm p}}
\newcommand{\rpinn} {r_{\rm p, \, inn}}

\begin{document}
\maxdeadcycles=200	
\title[Detectability, triples, GR vs MOND]   
{Wide Binary Gravity Test: Detectability and Impact of Triple System Contamination}
\date{\draftdate}
	
\author{P. Shepherd} 
\email[E-mail: ]{p.d.shepherd@qmul.ac.uk}
\author{W. Sutherland} 
\email[E-mail: ]{w.j.sutherland@qmul.ac.uk}
\author{C. Pittordis} 
\email[E-mail: ]{cp.pittordis@gmail.com}
           
\affiliation{School of Physical and Chemical Sciences, Queen Mary University of London, Mile End Road, London E1 4NS, UK.}
	
\begin{abstract} 
Using the refined triples model introduced in \citet{Pittordis_2025} we provide an update on the long term prospects for triple system detection in wide ``binary" systems first modelled in \citet{Manchanda_2023}. We include a description of the kinematic properties of the $\sim 6 \%$ of all triples that will remain undetectable and that must be accounted for in any future wide binary gravity test (``WBT"). We also model the triple systems detectability and kinematics in two separate studies that solely used \GAIA DR3 data for sample cleansing, in order to perform their WBT, and that reached opposite conclusions. \citet{Pittordis_2025} explicitly accounted for the $\sim 37 \%$ of all triple systems that were undetected through forward modelling, resulting in a final wide ``binary" sample comprising $\sim 18 \%$ triples. In contrast, \citet{Hernandez_2023} assumed a pure binary sample. We estimate that $\sim 18 \%$ of all triple systems passed the data cuts used in \citet{Hernandez_2023}, which resulted in a final wide ``binary" sample comprising $\sim 10 \%$ triples. Those triples mimic MOND gravity at low accelerations but are not distinguishable from binary system Newtonian gravity at high accelerations. We conclude that assessments of wide binary sample contamination by triple systems should not be based solely on analysis of the high acceleration regime and that explicit modelling of the triples population detectability and kinematics after data cleansing is required to reliably perform the WBT.   
		
\end{abstract}
\maketitle
	
\section{Introduction}
\label{sec:intro}

The flat rotation curves of spiral galaxies have been explained, in the context of Newtonian gravity, by assuming that a massive halo of dark matter surrounds the galaxies (\citet{Ostriker_Peebles_1973}). Dark matter is also required to explain larger structures
such as galaxy clusters and the cosmic microwave
background within the $\Lambda$CDM cosmological model (\citet{Planck_2015}). However, dark matter has yet to be discovered experimentally (e.g. \citet{Bo_2024} and \citet{Akerib_2026}), which provides the motivation to explore alternative gravity models. Modified Newtonian Dynamics (``MOND"), first proposed by \citet{Milgrom_1983}, explains the galactic rotation curves, alongside a variety of other phenomena, such as elliptical galaxy velocity dispersions, without the need for dark matter. MOND is reviewed in detail by \citet{Famaey_McGaugh_2012}. 

The key postulate of MOND is that, below a threshold low acceleration $a_0\approx1.2\times10^{-10}\msecsq$ (``MOND regime"), the acceleration in MOND is greater than predicted by Newtonian gravity. Wide binary star systems with separations of $\gtrsim7\kau$ have accelerations that place them in the MOND regime, though some small deviations relative to Newtonian gravity are expected down to $\sim1\kau$. Based on the estimated local dark matter density of \citet{McKee_2015} wide binary star systems contain only a few Earth masses of dark matter and so in principle can distinguish between Newtonian and MOND models without uncertainties due to the distribution of dark matter.

However, another important potential degeneracy remains. A key challenge in the WBT is to remove and/or account for kinematic contaminants in the form of higher order systems that might otherwise mimic a MOND signal. This was pointed out by \citet{Clarke_2020} based on the  evidence of high velocity tails in \GAIA DR2 data distributions first shown by \citet{Pittordis_2019} [hereafter \citetalias{Pittordis_2019}]. Such tails are also  present in \GAIA DR3 data (e.g. \citet{Pittordis_2025} [hereafter \citetalias{Pittordis_2025}] Figure 9) and cannot be explained by either gravity theory operating on pure binary systems. 

Studies of the WBT in recent years have resulted in claims both in favour of MOND (\citet{Hernandez_2022}, \citet{Hernandez_2023} [hereafter \citetalias{Hernandez_2023}], \cite{Hernandez_VNA_2024}, \citet{Hernandez_2025}, \citet{Chae_2023}, \citet{Chae_2024a}, \citet{Chae_2024b}, \citet{Chae_2025a}, \citet{Yoon_2025}, \citet{Chae_2026a}, \citet{Chae_2026b}) and in favour of Newtonian gravity (\citet{Pittordis_2023} [hereafter \citetalias{Pittordis_2023}], \citet{Banik_2024}, \citetalias{Pittordis_2025}, \citet{Cookson_2026}). 

The common themes that are apparent in the methodologies of the above studies are as follows. Those studies that favoured MOND either assumed that their data cleansing techniques resulted in pure or ``statistically pure" (see e.g. \citet{Chae_2024b}) binary samples with negligible or inconsequential kinematic contaminants remaining; or they fitted the fraction of higher order contaminant systems in their samples using the lowest separation, highest acceleration, separation bin (``Newtonian regime"), where the gravity theory predictions converge, and then assumed that fraction applied across all separations. In contrast, the studies that found in favour of Newtonian gravity (with the exception of \citet{Cookson_2026}) accepted that kinematic contaminants would be present in their samples after data cleansing and fixed or statistically fitted the fraction of higher order contaminant systems in their samples across all separation bins. 

\citet{Manchanda_2023} [hereafter \citetalias{Manchanda_2023}] modelled the future detectability of third stars in apparent wide ``binary" systems. They concluded that, with the full 10 year \GAIA mission astrometric data and extensive ground based follow up observations, including accurate radial velocity shift measurements alongside high quality direct, speckle and coronagraph imaging, that a residual 5 - 15 \% of triple systems would avoid detection. In light of that work and the fact that currently available \GAIA DR3 data extends to just 34 months, the validity of claims of pure binary samples should be examined carefully.

The binary 3D separation, $\mathbf{r}_{3D}$, is not observable as the line-of-sight separation is typically well below the precision even of \GAIA distance measurements. \GAIA radial velocity precision of order $\kms$ (\citet{Katz_2023}) is much higher than the few tens of $\ms$ required for the WBT. Hence this work is primarily based upon the use of the much more accurate 2D, plane of the sky, \GAIA position and velocity measurements. However, Section \ref{sec:lt} does include allowance for future, much more accurate, radial velocity measurements by other instruments.  

This contribution updates the \citetalias{Manchanda_2023} results by using the more realistic triple model introduced in \citetalias{Pittordis_2025}. It includes extending the analysis to lower separations to examine the sensitivity of the Newtonian regime kinematics to the presence of triple systems. It also expands upon \citetalias{Pittordis_2025} analysis to illustrate the efficacy of various data cleansing techniques using \GAIA DR3 data. Finally, it examines the data cuts of \citetalias{Hernandez_2023}, again using \GAIA DR3 data, to estimate the proportion of residual triple systems that remained in the cleansed sample and their kinematic effects. The impact of those residual triple systems on the WBT was then assessed.

The plan of the paper is as follows: in Section~\ref{sec:triple_model} we describe the basis for the triple system model used for analysing third star detectability and kinematics, in Section~\ref{sec:lt} we present updated long-term triple system detectability prospects, refinements compared to \citetalias{Manchanda_2023} and the kinematic properties of residual undetected systems. In Section~\ref{sec:pss25} we revisit \citetalias{Pittordis_2025}, presenting in detail the effectiveness of each of the data cuts, the kinematic properties of the surviving triples population and provide an update on the WBT statistical fits with separations extended down to 0.625$\kau$; and in Section~\ref{sec:hern} we model the effectiveness of the data cuts in \citetalias{Hernandez_2023}, the kinematic properties of the surviving triples population and their impact on the WBT gravity assessment. Caveats and limitations are discussed in Section~\ref{sec:caveats}. We provide our conclusions in Section~\ref{sec:conc}. 

\section{Triple System Modelling}
\label{sec:triple_model}

The key elements of the triple system simulations used in this work are described in detail in Section 3.3 of \citetalias{Pittordis_2025}. All modelling in this work is based upon Newtonian gravity unless stated otherwise. Our model triples are labelled so that stars 2 and 3 are the close inner binary, with $M_2 > M_3$, while the wide system comprises star 1 orbiting the barycentre of 2+3.

For simplicity the outer and inner orbits are treated as independent. They are each solved in their own planes, the inner orbit is then rotated by applying a random 3D rotation matrix $\mathbf{R}$. In 3D the resulting ``observed" velocity $\mathbf{v}_{3D}$ is

\begin{equation} 
\label{eq:v3dobs}
	\mathbf{v}_{3D} = \mathbf{v}_{out} - f_{pb} \, \mathbf{R}\mathbf{\langle{v}_{inn}\rangle}
\end{equation}
where $\mathbf{v}_{out}$ is the outer orbit velocity (star 1 relative to the barycentre of 2+3), and $\mathbf{\langle{v}_{inn}\rangle}$ is the mean relative velocity between stars 2+3 over the \GAIA baseline. $\mathbf{\langle{v}_{inn}\rangle}$ is scaled down by a dimensionless factor $f_{pb} \le 0.5$, defined as the fractional offset between the ``observable centre" and the barycentre of stars 2+3 relative to their actual separation, as expressed in equation 17 of \citetalias{Pittordis_2025}.

Each simulated triple system is ``observed" at 20 random phases and 5 random viewing angles for each phase. The simulated projected velocity difference ${\dvp}$ and projected separation $\rp$ are then evaluated by projecting $\mathbf{v}_{3D}$ and the 3D separation, $\mathbf{r}_{3D}$, perpendicular to the random viewing vector. Inner and outer orbit eccentricity, semi-major axis and mass distributions, all of which are based on priors from survey data, are described in detail in \citetalias{Pittordis_2025}. The simulations also include modelling of perspective effects and proper motion noise (respectively described in Sections 3.2.1 and 3.2.2 of that work).

As in \citetalias{Pittordis_2019}, \citetalias{Pittordis_2023} and \citetalias{Pittordis_2025} we define 
\begin{equation} 
	v_c(\rp) \equiv \sqrt{G M_{tot} / \rp} 
	\label{eq:vc} 
\end{equation} 
to be the Newtonian circular-orbit velocity at a simulated projected separation $\rp$ of a binary system of total mass $M_{tot}$; and we then divide the simulated projected velocity difference by the above to obtain the dimensionless ratio 
\begin{equation} 
	\vtilde \equiv \frac{\dvp }{ v_c(\rp) } \ .  
        \label{eq:vtilde} 
\end{equation} 

The $\vtilde$ parameter is then used to produce histograms of simulated velocity data for the purposes of describing sample kinematics and impacts upon the WBT.

Details on the modelling of third star detectability by various observational equipment and techniques will be discussed in Sections \ref{sec:lt}, \ref{sec:pss25} and \ref{sec:hern}.

\subsection{Extending the $\rp$ range of PSS25}
\label{sec:diff_PSS25}

\citetalias{Pittordis_2025} analysed a projected separation range $\rp = 1.25 - 20 \kau$; at the low end, MOND effects are small but not negligible. Below, we extend this downward with two additional bins $0.625 - 0.88 \kau$ and $0.88 - 1.25 \kau$, where our MOND model is almost identical to Newtonian gravity. The choice of a 0.625 $\kau$ limit gives angular separations $\geq$ 2 arcsec. This is a practical lower limit as separations below 0.625 $\kau$ would suffer from significant data incompleteness, based on the roll-off of sample density evident below that separation ($\log_{10} (\rp) < 2.8$) in Figures 3 and 4 of \cite{Pittordis_2025}, possibly due to resolution or windowing effects in the \GAIA data. To accommodate the additional separation bins, while avoiding edge effects, the minimum outer orbit semi-major axis $\hat{a}_{out}$ was reduced from 0.3 $\kau$ (in \citetalias{Pittordis_2025}) to 0.2 $\kau$ (this work). 

\subsection{Model differences vs Manchanda et al (2023)}
\label{sec:diff_Manch}

\citetalias{Manchanda_2023} was focussed on third star detectability, not kinematics, and so rather oversimplified distributions were used to span the parameter space. This paper updates to more observationally realistic distributions. The following is a list of the changes from \citetalias{Manchanda_2023}:

\begin{itemize} 
\item[i)] Simulated proper motion noise in the \GAIA data is now included. 
\item[ii)] Simulated perspective effects in the \GAIA data are now included. These are quasi-exact because the full 3D properties of the simulated systems are projected to 2D.
\item[iii)] For the purposes of calculating $v_c(\rp)$ in equation \ref{eq:vc} the apparent mass of star 2 is now based on the combined luminosity of stars 2 and 3 and not the sum of star 2 and the (unobservable) star 3 masses.
\item[iv)] We use the \citet{Kroupa_2013_IMF} main sequence initial  mass function for stars 1 and 2, with a multiplier $(M/0.95 \msun)^{-2.5}$ for $M > 0.95 \msun$ to give a present day mass function instead of the \citetalias{Manchanda_2023} flat distribution between 0.01 - 0.7 $\msun$ followed by declining with a -2.35 power law above 0.7 $\msun$.  
\item[v)]  Star 3 mass is assigned $M_3 = q \,M_2$ with $q$ uniform in the range $[0.02, 1]$ instead of the \citetalias{Manchanda_2023} random picks from the same distribution used for Stars 1 and 2.
\item[vi)] The outer orbit eccentricity distribution is based upon the power law $f(\hat{e}_{out}) = (1+\gamma) \hat{e}_{out}^\gamma $ with $\gamma = 1.3$ of \citet{Hwang_2022} instead of the \citetalias{Manchanda_2023} linear model $f(\hat{e}_{out}) = 0.4 + 1.2\hat{e}_{out}$ of \citet{Tokovinin_2016}. \footnote{For MOND gravity models, orbits are generally not closed ellipses, so they are not strictly defined by the standard Keplerian parameters $a_{out}$; $e_{out}$. As in 
\citetalias{Pittordis_2019}, \citetalias{Pittordis_2023} and \citetalias{Pittordis_2025}, MOND gravity orbits are parametrised using the effective orbit size $\hat{a}_{out}$ and quasi-eccentricity $\hat{e}_{out}$.  $\hat{a}_{out}$ is defined as the separation at which the
simulated relative velocity is equal to the circular-orbit velocity (in the current MOND gravity model). We then define $\theta_{circ}$ to be the angle between the relative velocity vector and the tangential direction when the orbital separation crosses $\hat{a}_{out}$. Then $\hat{e}_{out} \equiv sin(\theta_{circ})$. These definitions coincide with the usual Keplerian $a_{out}$; $e_{out}$ in the case of Newtonian gravity.}
\item[vii)] The outer orbit semi-major axis distribution is based upon the power law $p(\hat{a}_{out}) \propto \hat{a}_{out}^{-1.6}$ instead of the \citetalias{Manchanda_2023} basis of uniform in $\log(\hat{a}_{out})$. 
\item[viii)] The inner orbit semi-major axis, $a_{inn}$, picks are based upon the distribution of \citet{Offner_2023} instead of the \citetalias{Manchanda_2023} basis of uniform in $\log(a_{inn})$.
\item[ix)] The inner orbit maximum $a_{inn}$,  stability limit, is based upon the fitting formula of \citet{Tokovinin_2014}:

\begin{equation} 
 \frac{a_{inn} }{ \hat{a}_{out}} \le \mathrm{max}( 0.342 (1 - \hat{e}_{out})^2 \, , 0.01) 
\label{eq:ainnmax} 
\end{equation} 
instead of the \citetalias{Manchanda_2023} basis of 0.2 $\hat{a}_{out}$.

To avoid any bias the simulation makes random picks from the distributions of $a_{inn}$, $\hat{a}_{out}$ and $\hat{e}_{out}$. If they meet the condition in equation \ref{eq:ainnmax} they are accepted, otherwise all of the picks are rejected and a new set of random picks is drawn and the stability condition retested. 

A consequence of equation \ref{eq:ainnmax} is that the outer orbit eccentricity distribution for triple system simulations does not completely follow the \citet{Hwang_2022} distribution, which would give a monotonically increasing frequency with eccentricity. For a given $a_{inn}$ distribution, high $\hat{e}_{out}$ values leave little ``room" for a stable inner orbit as it would be subject to perturbation by star 1 as the outer orbit reaches peri-centre. Figure \ref{fig:ecc_out} shows a drop off at higher ($\hat{e}_{out}\gtrsim 0.8$) outer eccentricities. It is likely that the \citet{Hwang_2022} sample included some undetected triple systems. The presence of triples would tend to randomise the measured angle between the velocity, $\mathbf{v_{2D}}$, and position, $\mathbf{r_{2D}}$, plane of sky vectors required to determine the eccentricity, hence suppressing the overall value of $\gamma$ for the sample, as suggested by \citet{Banik_2024}. Figure \ref{fig:ecc_out} also implies that, given some triples contamination, the underlying pure binary eccentricity distribution within the sample would have a value of $\gamma > 1.3$, if \citet{Hwang_2022} measurements were perfect.

\begin{figure} 
	\includegraphics[width=\linewidth]{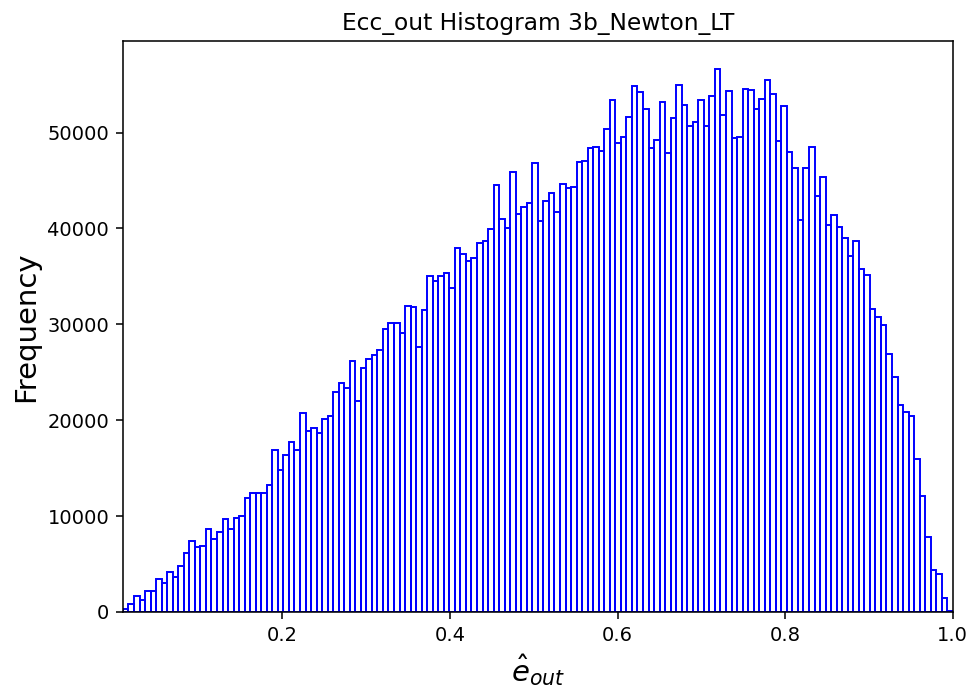}
    \caption{Outer orbit eccentricity, $\hat{e}_{out}$, distribution of simulated triple systems between 0.625 - 20 $\kau$.} 
	\label{fig:ecc_out} 
\end{figure}

\item[x)] \label{sec: ainn min} From a detectability perspective, by far the most significant change is that $\mathbf{\langle{v}_{inn}\rangle}$ is now the time averaged inner-orbit velocity over the relevant \GAIA baseline, i.e. the net displacement divided by the time baseline, to account for short period orbit wrapping. \citetalias{Manchanda_2023} calculated instantaneous inner orbit velocities. The latter placed a significant constraint on the lower limit of the inner orbit semi-major axis to avoid predicting very high velocities that would not reflect the, averaged, \GAIA data. This change has resulted in the minimum inner orbit, $a_{inn}$ being reduced from 3.2 $\au$ in \citetalias{Manchanda_2023}  to 0.1 $\au$ for this work. The consequences of this are most prominent when reassessing the prospects of high accuracy radial velocity measurements to detect short period systems and this will be further discussed in Section \ref{sec:lt}.    
\end{itemize} 

In the following, detectability results are presented in notional groups of outer orbit projected separation, $\rp$, bins. The Newtonian regime is defined as within the separation range 0.625 - 1.25$\kau$. The Transition regime follows, with a range 1.25 - 5$\kau$. Finally the MOND regime, identical to the entire range explored by \citetalias{Manchanda_2023} to make comparisons straightforward, is defined as between 5 - 20$\kau$.    

\begin{figure} 
	\includegraphics[width=\linewidth]{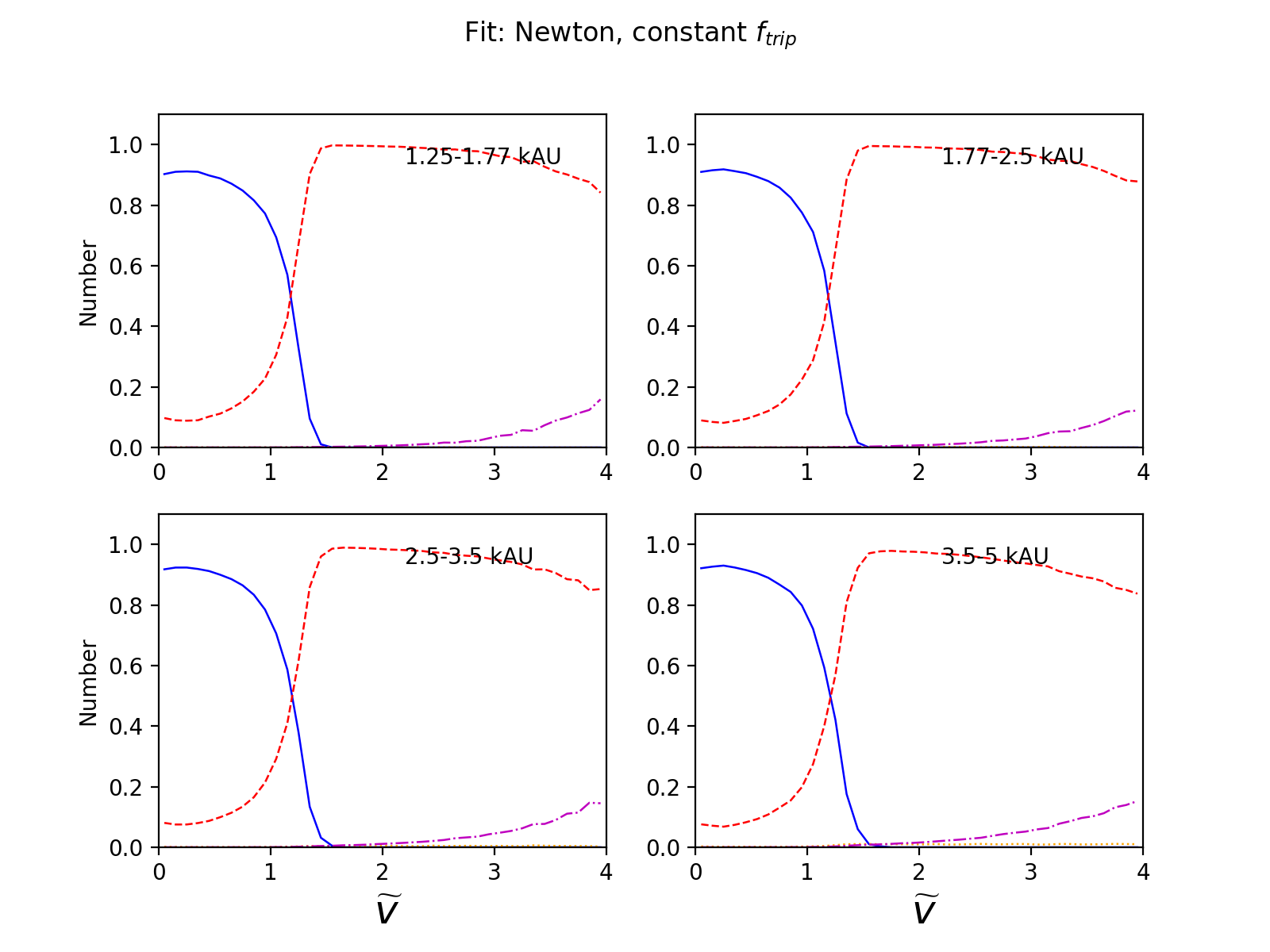}
    \includegraphics[width=\linewidth]{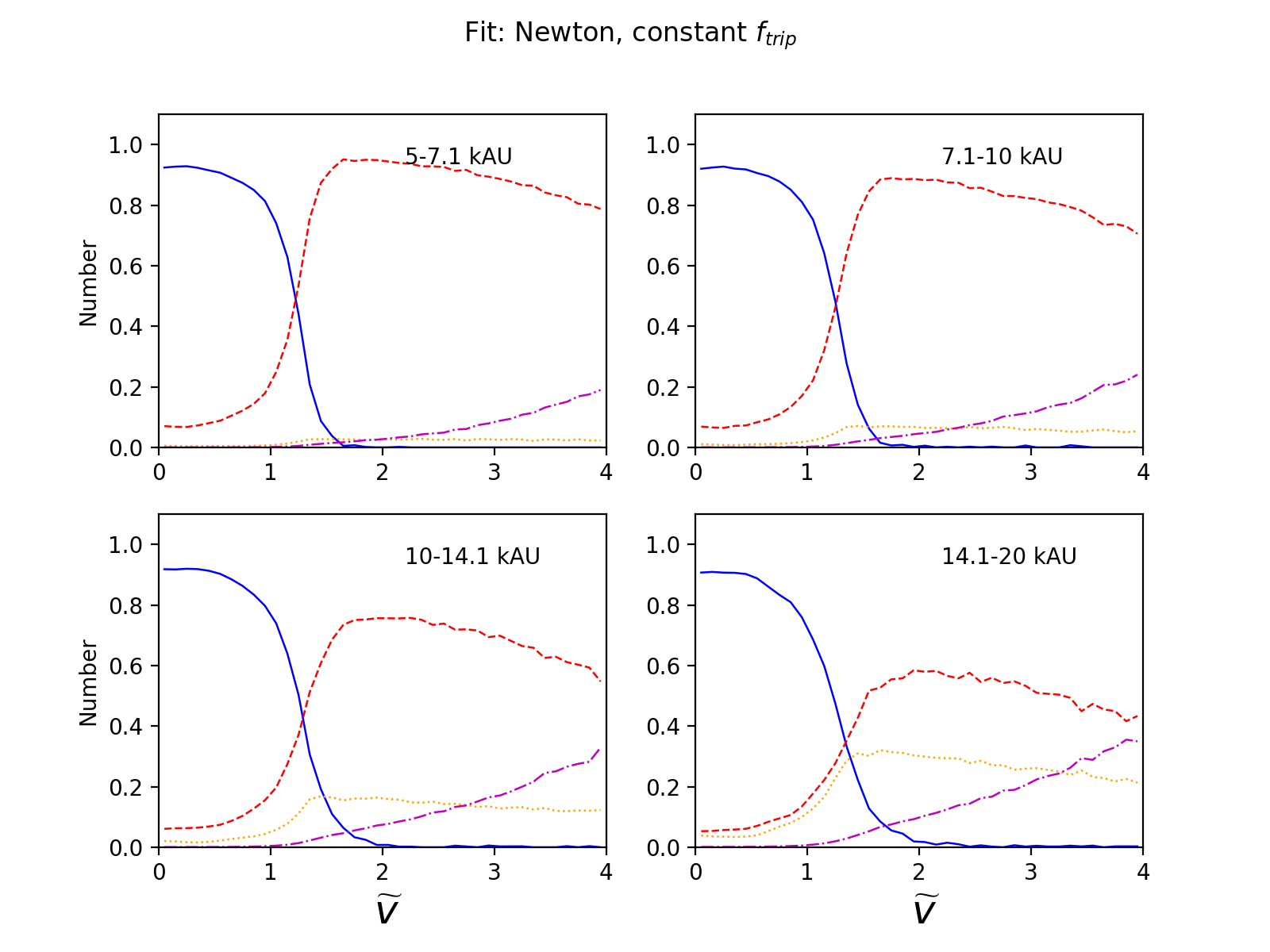}
    \caption{The fractional contributions of binaries, triples and other contaminants to the model total in the best-fit model from \citetalias{Pittordis_2025}, as a function of $\vtilde$ for various $\rp$ slices. Solid blue line = binaries, dashed red line = triples, dotted yellow line = fly-bys and dot-dashed purple line = line of sight contaminants. The eight panels show different $\rp$ slices as labelled in the legend at upper right.} 
	\label{fig:fracs_vs_vtilde} 
\end{figure}

This work also utilises a revised $\vtilde$ binning relative to \citetalias{Manchanda_2023}. Figure \ref{fig:fracs_vs_vtilde} illustrates the proportion of modelled binary, triple and other systems vs. $\vtilde$ for each $\rp$ bin in the best Newtonian model fit against the \GAIA data of \citetalias{Pittordis_2025}. In the range $0 < \vtilde \leq 0.8$ the majority of systems are expected to be binary. Between $0.8 < \vtilde \leq 1.5$ a mixture of binary and triple systems is expected to be present. In the range $1.5 <\vtilde \leq 8.0$ almost all systems should be either triples, fly-bys or line of sight contaminants. Fly-bys and line of sight contaminants ramp up for $\vtilde > 3.0$. Additionally, \citetalias{Pittordis_2025}, Section 4.1, noted that a key prediction of their MOND model was an excess vs. Newtonian gravity in the region $0.8 \leq \vtilde \leq 1.2$. Therefore, for follow-up surveys, the $0.8 < \vtilde \leq 1.5$ bin is the most sensitive in terms of constraining the triples fraction present in a sample and for looking for a MOND signal. As the range $1.5 < \vtilde < 3.0$ is predicted to be heavily dominated by triples, this can also be tested by follow-up of a relatively small random subsample.

\section{Long-term Triple System Detection Prospects} 
\label{sec:lt}
Here we assess long-term prospects using the eventual 10-year \GAIA data plus extensive ground-based follow-up  observations. The third star detection methods modelled in this section are essentially the same as those described in Section 3 of \citetalias{Manchanda_2023} although some of the parameters have been refined. In brief, the methods modelled are:
\begin{itemize} 
\item[a)] Imaging with a Rubin class optical telescope with model point spread function. \citetalias{Manchanda_2023} used the deliberately pessimistic 1.5 arcsec seeing to put a lower limit on the detectable fraction; here we change to a more realistic 0.9 arcsec. The Moffat profile exponent index remains at $\beta$ = $2.5$. 
\item[b)] Full orbit astrometry over the 10 year \GAIA mission with detection of photocentre shift $> 500 \muas$ based on the geometric mean of the semi-major and semi-minor axes to account for orientation effects (this work) vs. based only on the semi-major axis (\citetalias{Manchanda_2023}).
\item[c)] Partial orbit astrometry over the 10 year \GAIA mission based on detection of the angular acceleration of the photocentre $>25\muasy$. This threshold is based on an internal simulation study (unpublished) vs. $>40\muasy$ (\citetalias{Manchanda_2023}).
\item[d)] Speckle imaging with Alopeke and Zorro instruments at Gemini N/S class instruments.
\item[e)] Coronagraphy with an ERIS on ESO VLT class instrument with $10^{-3}$ contrast limit and a lower mass limit for star 3 of 0.06 $\msun$.
\item[f)] Radial velocity drift detected by an instrument with a single epoch precision of 30 $\ms$ over an arbitrary 5 year baseline.
\item[g)] Splitting of lines in single epoch spectrum with the difference in star 2 and 3 radial velocities $> 20 \kms$. This almost never occurs in our relevant parameter space and so appears to be unimportant.
\end{itemize}

As in \citetalias{Pittordis_2025}, triple systems were simulated to a maximum distance of 300 pc, and accepted where both stars 1 and 2 were brighter than G = 17 mag.\\

Presentation of the detectability of the third star is based on a lowest cost first hierarchy. \GAIA 10-year data and Rubin direct imaging, when available, are treated as ``free". Other methods require future, targeted, observation campaigns.

Firstly, detectability via \GAIA full and partial astrometry is evaluated. Next, in the higher $\rpinn$, hence longer period region of the parameter space, direct imaging detectability is evaluated. That exhausts the ``free" methodologies. 

This is followed by evaluation of detectability by speckle imaging, including identification of the overlap with \GAIA partial orbit astrometry, where waiting for the latter is cheaper. If that fails, coronagraphy is assessed. Finally, differential radial velocity induced split spectral lines followed by radial velocity drift detectability are assessed. If all of the methods evaluated fail to give a signal of star 3, then the system is classified as not detectable.  

\begin{figure} 
	\includegraphics[width=\linewidth]{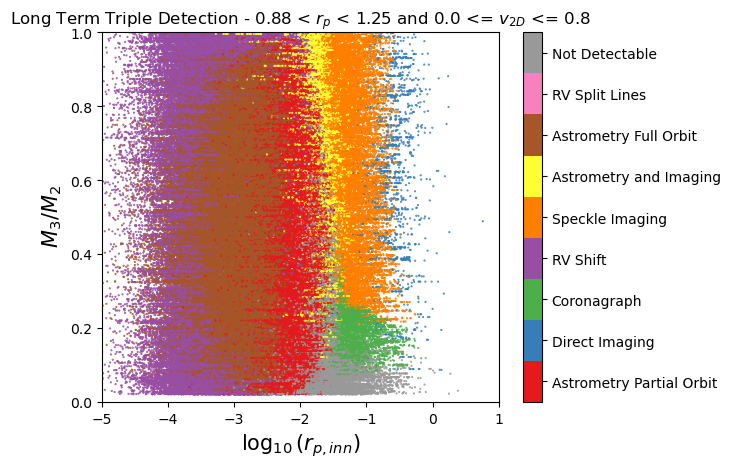}
    \includegraphics[width=\linewidth]{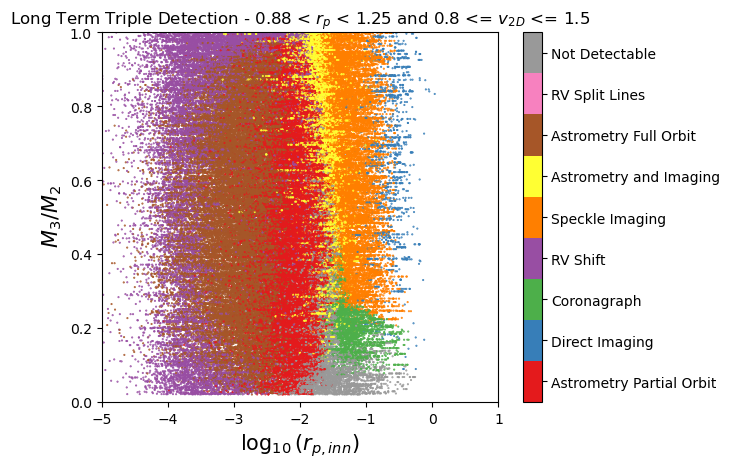}
    \includegraphics[width=\linewidth]{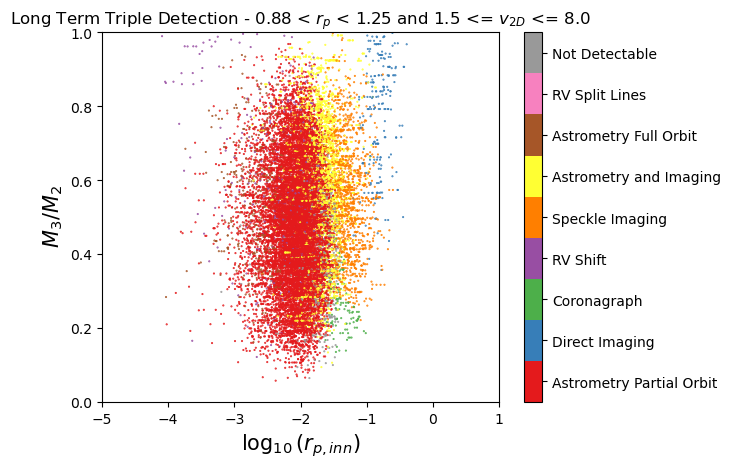}
    \caption{Long-Term Detectability of triples as a function of inner orbit projected separation (x axis) and mass ratio (y axis) for a slice $\rp$ = 0.88 - 1.25 $\kau$ in the Newtonian regime. Points are colour coded for detectability by various methods: Red = \GAIA partial orbit astrometry, Blue = Direct imaging, Green = Coronography (ERIS), Purple = Radial velocity shift, Orange = Speckle imaging, Yellow = Astrometry and imaging, Brown = \GAIA full orbit astrometry, Pink = RV split lines and Grey = Not detectable. Top panel: 0 < $\vtilde$ <= 0.8 ; middle panel: 0.8 < $\vtilde$ <= 1.5 ; bottom panel: 1.5 < $\vtilde$ <= 8.0.} 
    \label{fig:lt 0.88-1.25} 
\end{figure}

Figure \ref{fig:lt 0.88-1.25} shows detectability plots for an example $\rp$ bin in the Newtonian regime divided into the three $\vtilde$ bins described in Section \ref{sec:triple_model}. The y axis of the plots is the mass ratio of the close companion star 3 to star 2. The $f_{pb}$ (see equation \ref{eq:v3dobs}) maxima for unresolved stars occurs at $M_3/M_2 \sim 0.5$. As discussed in \citetalias{Pittordis_2025}, Section 3.3.1, the maximum time-averaged velocity of the inner orbit coincides approximately with a period $P \simeq 3.25 \, T$. For the full \GAIA mission $T = 10$ years, this coincides approximately with a semi-major axis $\log_{10}(a_{inn}/\kau) \simeq  -2$. This will give a lower separation $\log_{10}(\rpinn)$ after projection effects. Hence the highest $\vtilde$ triple systems are in the centre of the plots, as is clearly illustrated by the highest $\vtilde$ plot in the bottom panel.  

On the far left of the top and middle panels the shortest period, smallest $\rpinn$, orbits evade astrometric detection but induce the highest instantaneous radial velocities that can be detected (purple) by high precision instruments. This is a key difference relative to the \citetalias{Manchanda_2023} work which set a minimum $a_{inn}$ that was an order of magnitude larger, as discussed in Section \ref{sec: ainn min}. As a result, this work estimates a greater potential role for RV shift and short period \GAIA full orbit astrometric detection than \citetalias{Manchanda_2023} indicated. RV shift is especially effective in the lowest $\vtilde$ bin where the inner orbit velocities have significant components oriented in the radial direction, leaving only modest proper motion impacts. Moving right, \GAIA full orbit astrometry (brown) becomes effective, followed by \GAIA partial orbit astrometry (red) for larger $\rpinn$. The next region (yellow) shows the overlap between partial orbit astrometry and speckle imaging for brighter (larger $M_3/M_2$) targets. As $\rpinn$ continues to increase the inner orbital periods become sufficiently large that astrometric acceleration of the photocentre of star 2+3 is undetectable and speckle imaging (orange) is required for brighter targets, with coronagraphy (green) required for fainter targets. On the far right, direct imaging (blue) is effective at higher separations. The undetectable (grey) region is roughly bounded by $M_3/M_2 \lesssim 0.1$ and $ -2 < \log_{10}(\rpinn /  1 \kau) < -0.5$ which is expected to be populated primarily with very late M stars and cool brown dwarfs with separations $\geq 30 \au$.

A summary of the percentage of third stars detectable by the various methods in the Newtonian regime is provided in Table \ref{tab:lt 0.625-1.25}. The detectability prospects in this regime are good, ranging from $\sim 95-97\%$, depending on $\vtilde$ bin. 

\begin{table}[htbp]
\centering
\caption{Long Term third star detectability. Percentages of third stars detectable by various methods in selected $\vtilde$ bins. For simulated triples with outer projected separation 0.625 - 1.25 \kau, ``Newtonian regime".}
\label{tab:lt 0.625-1.25}
\resizebox{\linewidth}{!}{%
\begin{tabular}{lrrr}
\toprule
Method & $0 < \tilde{v} < 0.8$ & $0.8 < \tilde{v} < 1.5$ & $1.5 < \tilde{v} < 8$ \\
\midrule
\GAIA astrometry (full orbit) & 43.1 & 31.5 & 2.1 \\
\GAIA astrometry (partial orbit), and not imaging & 17.3 & 27.5 & 72.8 \\
RV Shift & 20.2 & 14.0 & 1.7 \\
RV Split Lines & 0.0 & 0.0 & 0.0 \\
Astrometry/RV and any imaging method & 4.5 & 7.4 & 14.0 \\
\midrule
Subtotal: Combined astrometry / RV & 85.2 & 80.4 & 90.7 \\
Coronographic imaging & 1.9 & 2.3 & 0.5 \\
Speckle imaging & 7.4 & 11.4 & 5.5 \\
Direct imaging & 0.6 & 0.9 & 0.8 \\
Not detectable & 4.9 & 5.0 & 2.5 \\
\bottomrule
\end{tabular}%
}
\end{table}

\begin{figure} 
	\includegraphics[width=\linewidth]{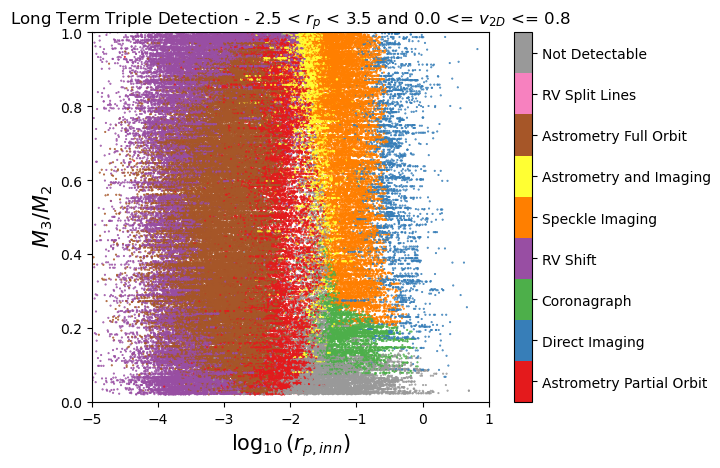}
    \includegraphics[width=\linewidth]{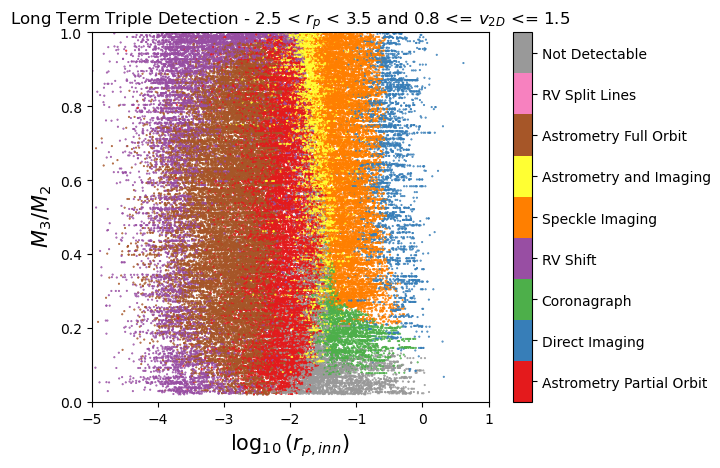}
    \includegraphics[width=\linewidth]{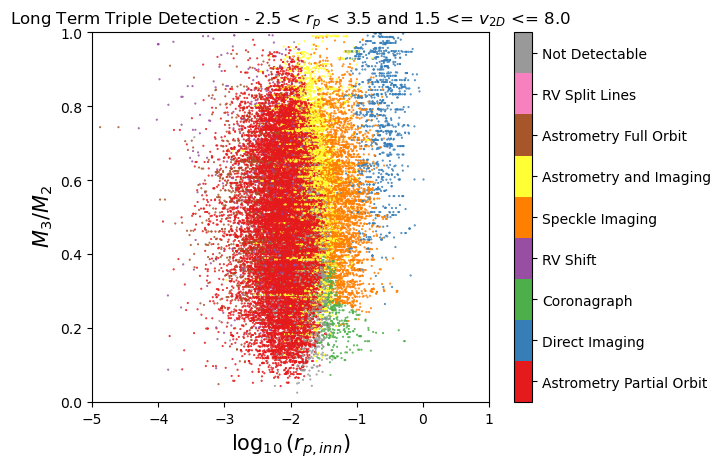}
    \caption{Long-Term Detectability of triples as a function of inner orbit projected separation (x axis) and mass ratio (y axis) for a slice $\rp$ = 2.5 - 3.5 $\kau$ in the Transition regime. Axes, colour coding and panels as Figure \ref{fig:lt 0.88-1.25}.} 
    \label{fig:lt 2.5-3.5} 
\end{figure}

Detectability plots for an example $\rp$ bin in the Transition regime are shown in Figure \ref{fig:lt 2.5-3.5}. The detectability method trends with $\rpinn$ and $M_3/M_2$ discussed in relation to the Newtonian regime also apply to the Transition regime. The latter plots are lower density, reflecting the distribution of $p(\hat{a}_{out}) \propto \hat{a}_{out}^{-1.6}$ and a hole appears in the centre of the top and middle panels, as the faster inner orbits in that region increasingly drive $\vtilde > 1.5$ and so preferentially populate the bottom panel. 

A summary of the percentage of third stars detectable by the various methods in the Transition regime is provided in Table \ref{tab:lt 1.25-5.0}. The detectability prospects in this regime are slightly lower than in the Newtonian regime, ranging from $\sim 94-96\%$, driven by a decline in the effectiveness of astrometry, partially offset by an increase in imaging success. This reflects the fact that larger inner orbits will remain stable as outer orbit separation increases (see equation \ref{eq:ainnmax}). 

\begin{table}[htbp]
\centering
\caption{Long Term third star detectability. Percentages of third stars detectable by various methods in selected $\vtilde$ bins. For simulated triples with outer projected separation 1.25 - 5.0 \kau, ``Transition regime".}
\label{tab:lt 1.25-5.0}
\resizebox{\linewidth}{!}{%
\begin{tabular}{lrrr}
\toprule
Method & $0 < \tilde{v} < 0.8$ & $0.8 < \tilde{v} < 1.5$ & $1.5 < \tilde{v} < 8$ \\
\midrule
\GAIA astrometry (full orbit) & 40.6 & 28.1 & 2.8 \\
\GAIA astrometry (partial orbit), and not imaging & 13.7 & 23.4 & 63.3 \\
RV Shift & 19.3 & 11.8 & 2.0 \\
RV Split Lines & 0.0 & 0.0 & 0.0 \\
Astrometry/RV and any imaging method & 4.2 & 7.4 & 13.9 \\
\midrule
Subtotal: Combined astrometry / RV & 77.8 & 70.6 & 82.0 \\
Coronographic imaging & 2.7 & 3.2 & 1.1 \\
Speckle imaging & 11.3 & 16.7 & 10.1 \\
Direct imaging & 2.1 & 3.3 & 2.8 \\
Not detectable & 6.1 & 6.2 & 4.0 \\
\bottomrule
\end{tabular}%
}
\end{table}

\begin{figure} 
	\includegraphics[width=\linewidth]{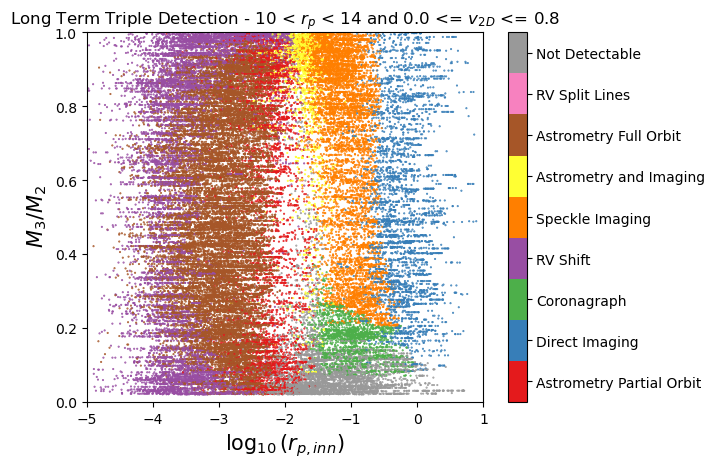}
    \includegraphics[width=\linewidth]{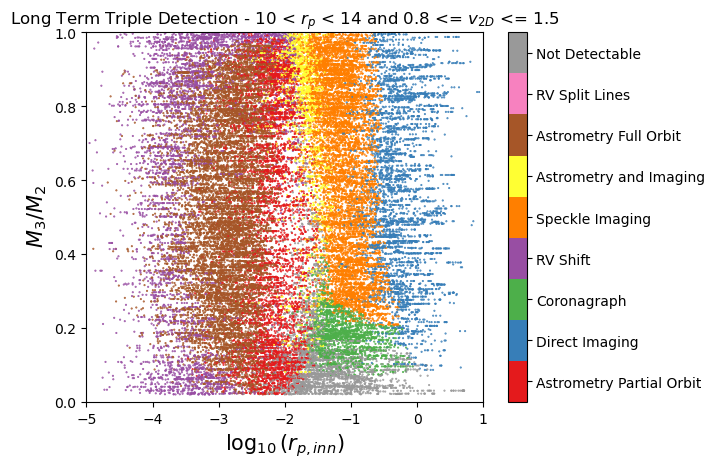}
    \includegraphics[width=\linewidth]{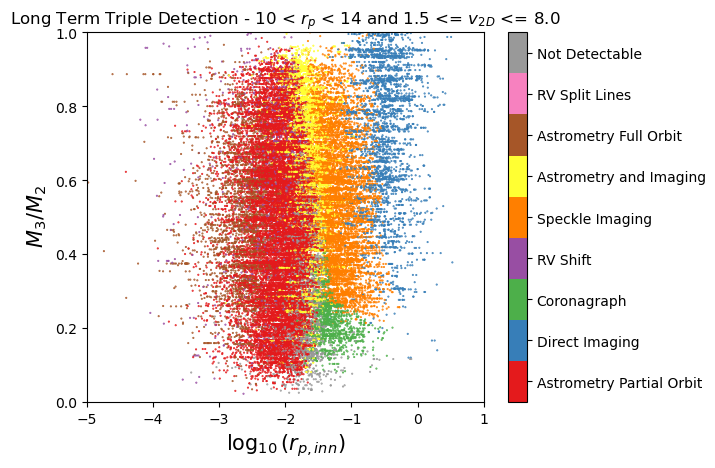}
    \caption{Long-Term Detectability of triples as a function of inner orbit projected separation (x axis) and mass ratio (y axis) for a slice $\rp$ = 10 - 14.1 $\kau$ in the MOND regime. Axes, colour coding and panels as Figure \ref{fig:lt 0.88-1.25}.} 
	\label{fig:lt 10-14.1} 
\end{figure}

Detectability plots for an example $\rp$ bin in the MOND regime are shown in Figure \ref{fig:lt 10-14.1}. Similar detectability trends and their drivers are as discussed  in relation to the Newtonian and Transition regimes. Sample density is lower and, the central higher inner orbit velocity ``hole" in the top and middle panels is even clearer. 

A summary of the percentage of third stars detectable by the various methods in the MOND regime is provided in Table \ref{tab:lt 5.0-20.0}. The detectability prospects in this regime are further reduced relative to the lower separation regimes, ranging from $\sim 93-94\%$ and for the same reasons discussed in relation to the Transition regime.  

\begin{table}[htbp]
\centering
\caption{Long Term third star detectability. Percentages of third stars detectable by various methods in selected $\vtilde$ bins. For simulated triples with outer projected separation 5.0 - 20.0 \kau, ``MOND regime".}
\label{tab:lt 5.0-20.0}
\resizebox{\linewidth}{!}{%
\begin{tabular}{lrrr}
\toprule
Method & $0 < \tilde{v} < 0.8$ & $0.8 < \tilde{v} < 1.5$ & $1.5 < \tilde{v} < 8$ \\
\midrule
\GAIA astrometry (full orbit) & 39.0 & 28.0 & 6.1 \\
\GAIA astrometry (partial orbit), and not imaging & 8.8 & 14.9 & 46.5 \\
RV Shift & 19.0 & 10.6 & 2.1 \\
RV Split Lines & 0.0 & 0.0 & 0.0 \\
Astrometry/RV and any imaging method & 3.3 & 5.3 & 12.5 \\
\midrule
Subtotal: Combined astrometry / RV & 70.1 & 58.9 & 67.2 \\
Coronographic imaging & 3.6 & 4.8 & 2.8 \\
Speckle imaging & 13.5 & 20.3 & 17.4 \\
Direct imaging & 5.5 & 8.5 & 6.8 \\
Not detectable & 7.3 & 7.4 & 5.9 \\
\bottomrule
\end{tabular}%
}
\end{table}

Overall, across all $\rp$ and $\vtilde$ bins, third star long term detectability is $\sim94\%$, leaving a residual non detectable $\sim6\%$. This is an improvement on the \citetalias{Manchanda_2023} detectability assessment of $\sim 80-95\%$, primarily driven by the increased role of RV shift and full orbit astrometry due to the reduced minimum $\rpinn$ limit.  

In the $0.8 < \vtilde \leq 1.5$ bin, which is most sensitive to MOND, $\sim5-7\%$ of triples are expected to evade long term detection, with the higher bound being in the MOND regime. These must be accounted for when the WBT is performed.

\begin{figure} 
	\includegraphics[width=\linewidth]{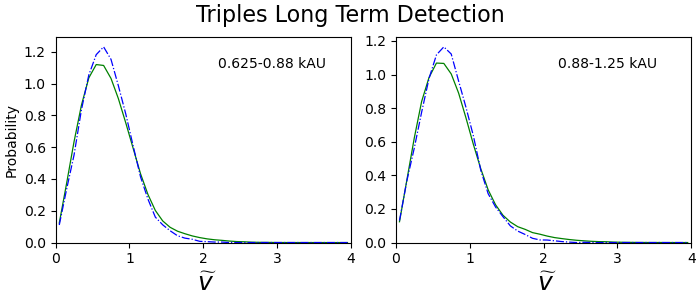}
    \includegraphics[width=\linewidth]{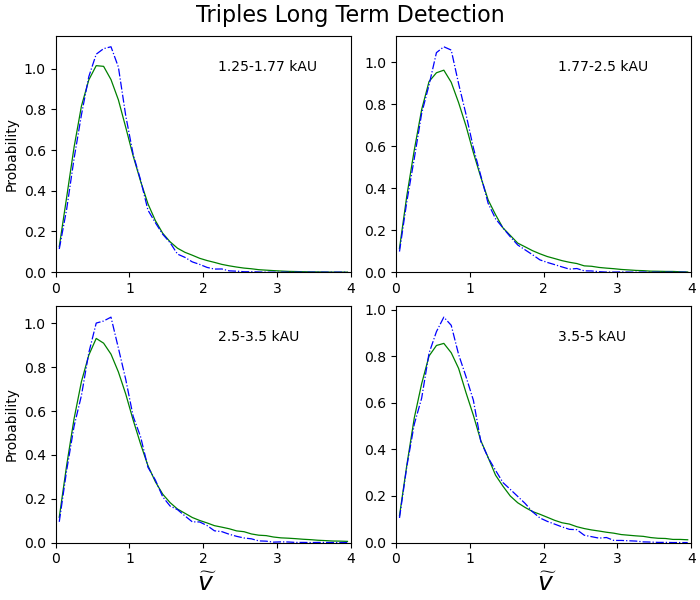}
    \includegraphics[width=\linewidth]{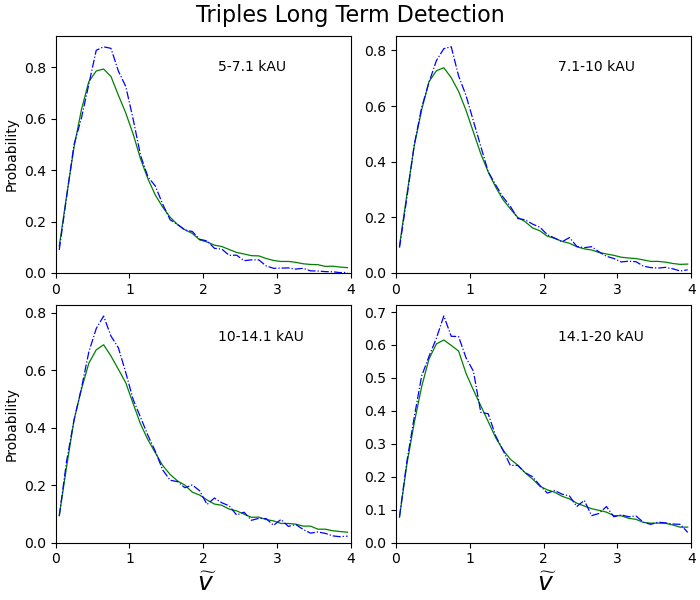}
    \caption{Distributions of $\vtilde$ for triples: all model triples (solid green) and those surviving long-term detection (dashed blue). Each panel shows an $\rp$ slice as shown in the legend at upper right.}
	\label{fig:lt vtilde} 
\end{figure}

For long-term future data fitting, we will need to model the distribution of $\vtilde$ for the undetectable triples. Figure \ref{fig:lt vtilde} gives $\vtilde$ histograms for the entire simulated triple population (solid green) and the residual non detectable triples (dot-dashed blue). The undetectable triples are significantly “slower” than the whole as a population. This reflects their position in the low $M_3/M_2$
(hence low $f_{pb}$) and longer period region of the detectability plots.

\section{Revisiting Pittordis et al 2025} 
\label{sec:pss25} 
This section revisits the detectability of triple systems in more detail as well as examining statistical fitting with separations extended down to 0.625 $\kau$.

The philosophy of \citetalias{Pittordis_2025} was to obtain a relatively large wide binary sample for statistical significance, which is especially important for the more sparsely populated, high $\rp$, bins. The authors utilised data cut techniques that reduced the contaminants population, including triples, but accepted that some level of contamination would remain in light of the results of \citetalias{Manchanda_2023} and their reliance solely on \GAIA data to perform data cleansing. They performed statistical fitting to the data with a flexible mixture of modelled binary, triple, fly-by and line of sight contaminant components. 
\subsection{Triple Systems Detection}
\label{sec: pss25 det}
The triples model used in Section \ref{sec:lt} originated from the work of \citetalias{Pittordis_2025}, including the systems' maximum 300 pc heliocentric distance.

The data cuts utilised, solely using \GAIA DR3 data, to remove triple systems are described in Sections 2.1, 2.2 and 2.4 of \citetalias{Pittordis_2025}. The modelling methodologies to simulate the impact of the data cuts was further described in Section 3.3.1 of that work.  In summary, the methods modelled, in the order that they were implemented in \citetalias{Pittordis_2025} are as follows:
\begin{itemize} 
\item[a)] A differential projected velocity cut, $\dvp \geq 5 \kms$. This data cut was designed to remove fly-by and line of sight contaminants. \citetalias{Pittordis_2025}, Section 3.3.1, showed that $\max\mathbf{\langle{v}_{inn}\rangle}$ coincides approximately with a period $P \simeq 3.25 \, T$. For \GAIA DR3, $T = 34$ months, which gives $\max \mathbf{\langle{v}_{inn}\rangle} \sim 12.8 \kms$ for $M_1 + M_2 = 1.5 \msun$. The maximum $f_{pb}$ for unresolved main-sequence pairs is $\simeq 0.25$ \footnote{Close binaries with a white dwarf, neutron star or black hole can have larger $f_{pb}$ values; we defer modelling these to a later paper.} and so the maximum $f_{pb}\mathbf{\langle{v}_{inn}\rangle} \sim 3.2 \kms$. A circular outer orbit with separation 0.625 $\kau$ has a speed of $\sim 1.5 \kms$ and so, as expected, none of our simulated triple systems are rejected by this $5 \kms$ cut.
\item[b)] A faint companions cut removed simulated systems where the third star had $G<20$ (the practical \GAIA detection limit), a contrast criterion of $\Delta G < 4$ \footnote{This results in a sharp cut-off at $M_3/M_2 \sim 0.5$. We defer investigating making $\Delta G$ a function of separation to future work.} was met and the close binary angular separation > 0.5 arcsec to ensure good resolution. 
\item[c)] An astrometric goodness of fit cut, RUWE > 1.2. See equations 18 - 20 of \citetalias{Pittordis_2025} for RUWE modelling details.
\item[d)] An ${\tt ipd\_frac\_multi\_peak} \leq 2$ cut based on a contrast criterion of $\Delta G < 4$ and the close binary angular separation > 0.3 arcsec. 
\item[e)] A Lobster cut where the inner binary is more than 0.4 mag above the equality line in the Lobster diagram (see Figure 1 of \citetalias{Pittordis_2025}), which corresponds to a mass ratio $M_3/M_2 > 0.8$.
\end{itemize}

\begin{figure} 
	\includegraphics[width=\linewidth]{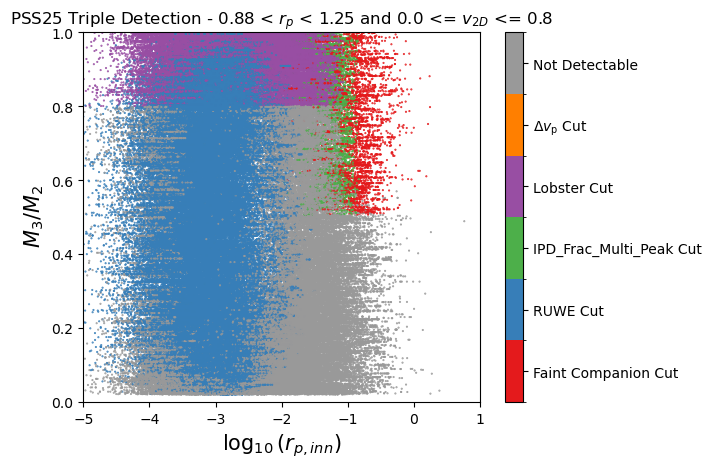}
    \includegraphics[width=\linewidth]{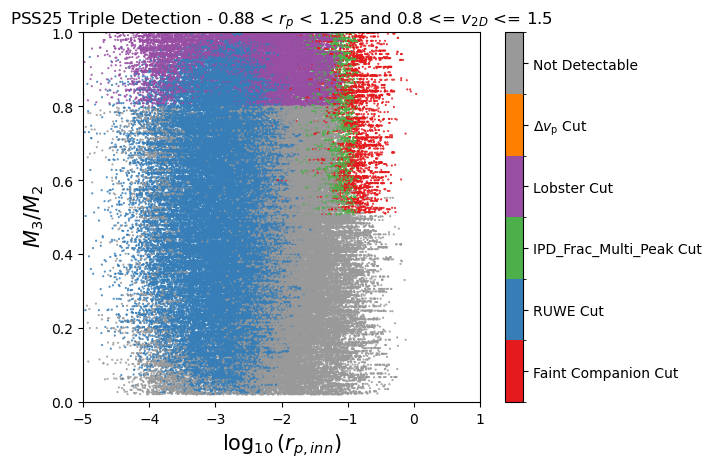}
    \includegraphics[width=\linewidth]{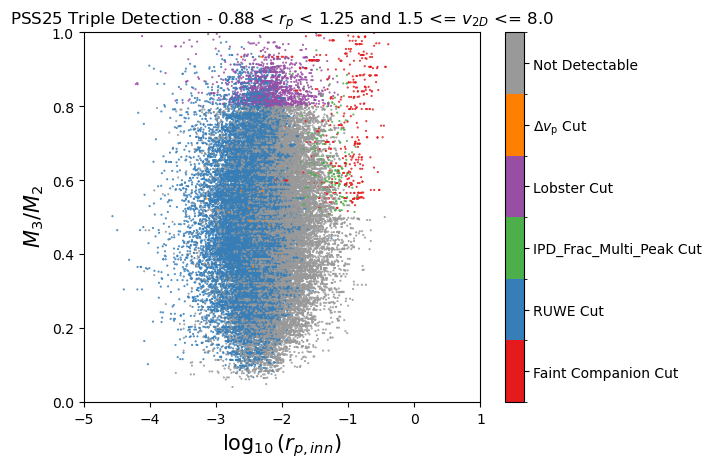}
    \caption{\citetalias{Pittordis_2025} Detectability of triples as a function of inner orbit projected separation (x axis) and mass ratio (y axis) for a slice $\rp$ = 0.88 - 1.25 $\kau$ in the Newtonian regime. Points are colour coded for detectability by various methods: Red = Faint companion cut, Blue = RUWE cut, Green = {\tt ipd\_frac\_multi\_peak} cut, Purple = Lobster cut, Orange = $\dvp$ cut and Grey = Not detectable. Top panel: 0 < $\vtilde$ <= 0.8 ; middle panel: 0.8 < $\vtilde$ <= 1.5 ; bottom panel: 1.5 < $\vtilde$ <= 8.0.} 
	\label{fig:pss25 0.88-1.25} 
\end{figure}

Detectability plots for an example $\rp$ bin in the  Newtonian regime are shown in Figure \ref{fig:pss25 0.88-1.25}. The top and middle panels, in contrast to the equivalent panels of Figure \ref{fig:lt 0.88-1.25} from the long term detectability assessment, show significant gaps (grey) in detectability. The first gap on the far left at very low $\rpinn$ is due to very close inner orbits producing astrometric displacements too small to fail the RUWE cut, combined with the low precision of \GAIA single-epoch radial velocities. To the right of that is a region (blue) where \GAIA RUWE astrometry is effective. RUWE has a similar profile to the combined long term combined full and partial orbit astronomy in Section \ref{sec:lt} but is, relatively, offset to the left of the Figure as DR3 baseline was 34 months vs 10 years for the full mission. RUWE sensitivity declines significantly for periods longer than \GAIA baseline. At the top of the plots, the Lobster cut (purple) simulation removes systems with $M_3/M_2 > 0.8$. Moving further to the right of the RUWE (blue) region is another, large, gap (grey) in detectability in the absence of speckle or coronagraphic imaging. Finally, moving further right, angular separations and luminosity ratios are sufficiently large that star 3 becomes resolvable by the ${\tt ipd\_frac\_multi\_peak}$ (green)  and faint companion (red) tests.

As was discussed in Section \ref{sec:lt}, the highest speed triple systems are in the centre of the plots, as is clearly illustrated by the bottom panel of Figure \ref{fig:pss25 0.88-1.25}. However, in contrast to the long term assessment, that $\vtilde$ bin has a significant gap in detectability (grey) in the absence of speckle or coronagraphic imaging.

A summary of the percentage of third stars detectable by the various data cuts in the Newtonian regime is provided in Table \ref{tab:pss25 0.625-1.25}. The detectability in this regime ranges from $\sim 60-70\%$, depending on $\vtilde$ bin.

\begin{table}[htbp]
\centering
\caption{\citetalias{Pittordis_2025} third star detectability. Percentages of third stars detectable by various methods in selected $\vtilde$ bins. For simulated triples with outer projected separation 0.625 - 1.25 \kau, ``Newtonian regime".}
\label{tab:pss25 0.625-1.25}
\resizebox{\linewidth}{!}{%
\begin{tabular}{lrrr}
\toprule
Method & $0 < \tilde{v} < 0.8$ & $0.8 < \tilde{v} < 1.5$ & $1.5 < \tilde{v} < 8$ \\
\midrule
$\dvp$  & 0.0 & 0.0 & 0.2 \\
Faint Companions & 1.6 & 2.4 & 0.6 \\
RUWE & 53.4 & 47.8 & 57.0 \\
IPD\_Frac\_Multi\_Peak & 1.5 & 2.2 & 0.5 \\
Lobster & 13.2 & 12.4 & 2.2 \\
Not detectable & 30.2 & 35.2 & 39.5 \\
\bottomrule
\end{tabular}%
}
\end{table}

\begin{figure} 
	\includegraphics[width=\linewidth]{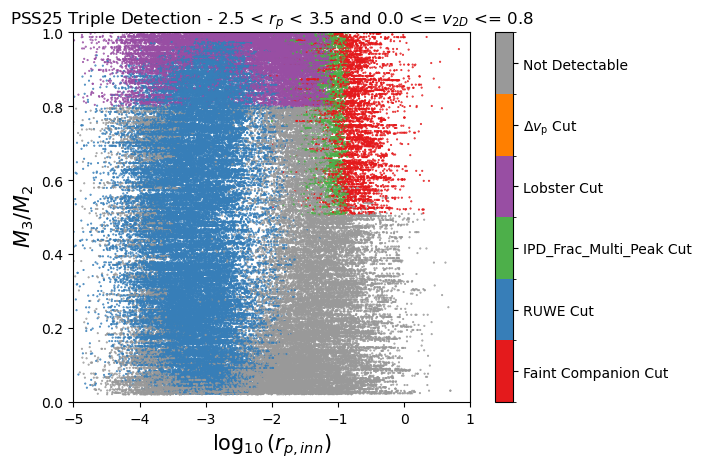}
    \includegraphics[width=\linewidth]{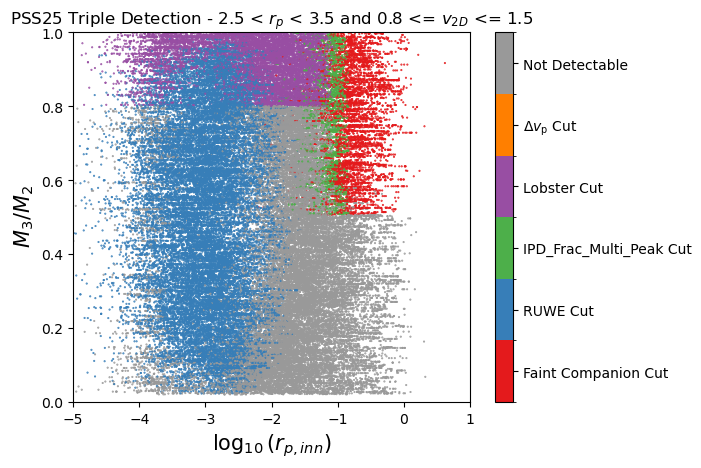}
    \includegraphics[width=\linewidth]{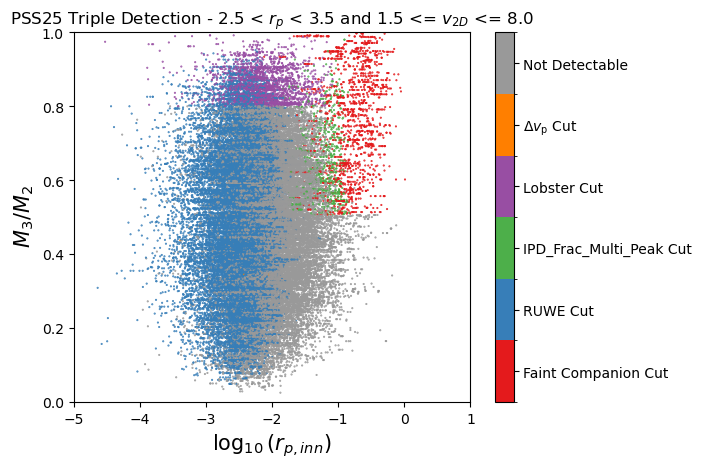}
    \caption{\citetalias{Pittordis_2025} Detectability of triples for a slice $\rp$ = 2.5 - 3.5 $\kau$ in the Transition regime. Axes, colour coding and panels as Figure \ref{fig:pss25 0.88-1.25}.} 
	\label{fig:pss25 2.5-3.5} 
\end{figure}

Detectability plots for an example $\rp$ bin in the Transition regime are shown in Figure \ref{fig:pss25 2.5-3.5}. As discussed in Section \ref{sec:lt}, the trends of sparser sample population density with larger outer orbit separation and lower detectability, driven by less effective astrometry partially offset by improved imaging, as the stable inner orbit separation distribution expands, are evident.  

A summary of the percentage of third stars detectable by the various data cuts in the Transition regime is provided in Table \ref{tab:pss25 1.25-5.0}. The detectability in this regime is somewhat lower than in the Newtonian regime, ranging from $\sim 55-67\%$.  

\begin{table}[htbp]
\centering
\caption{\citetalias{Pittordis_2025} third star detectability. Percentages of third stars detectable by various methods in selected $\vtilde$ bins. For simulated triples with outer projected separation 1.25 - 5.0 \kau, ``Transition regime".}
\label{tab:pss25 1.25-5.0}
\resizebox{\linewidth}{!}{%
\begin{tabular}{lrrr}
\toprule
Method & $0 < \tilde{v} < 0.8$ & $0.8 < \tilde{v} < 1.5$ & $1.5 < \tilde{v} < 8$ \\
\midrule
$\dvp$ & 0.0 & 0.0 & 0.0 \\
Faint Companions & 4.1 & 5.6 & 2.3 \\
RUWE & 46.4 & 40.5 & 48.2 \\
IPD\_Frac\_Multi\_Peak & 2.6 & 3.2 & 1.1 \\
Lobster & 14.3 & 12.4 & 3.5 \\
Not detectable & 32.5 & 38.1 & 44.9 \\
\bottomrule
\end{tabular}%
}
\end{table}

\begin{figure} 
	\includegraphics[width=\linewidth]{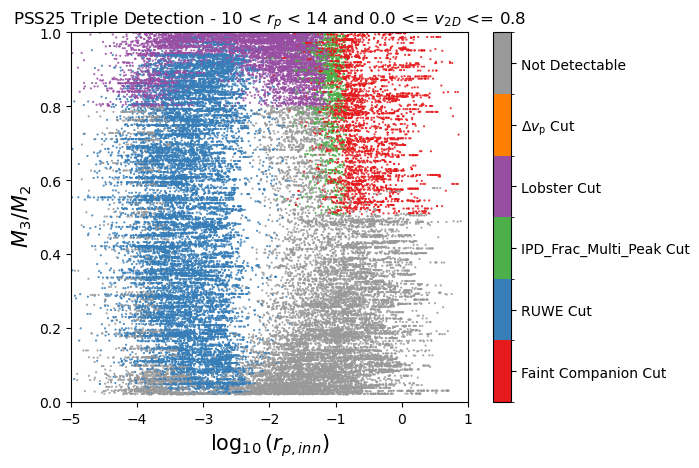}
    \includegraphics[width=\linewidth]{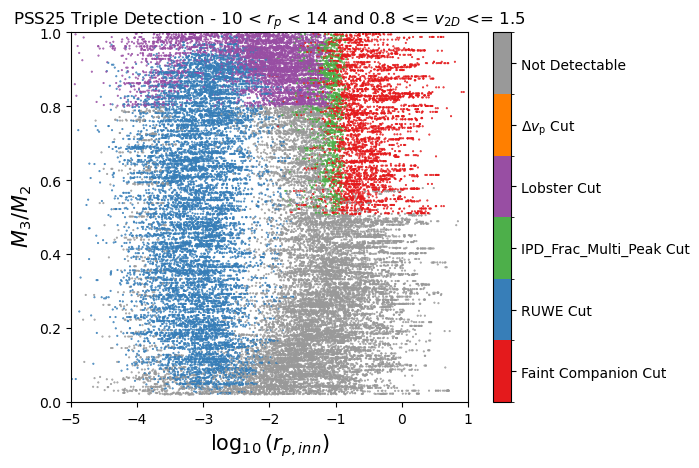}
    \includegraphics[width=\linewidth]{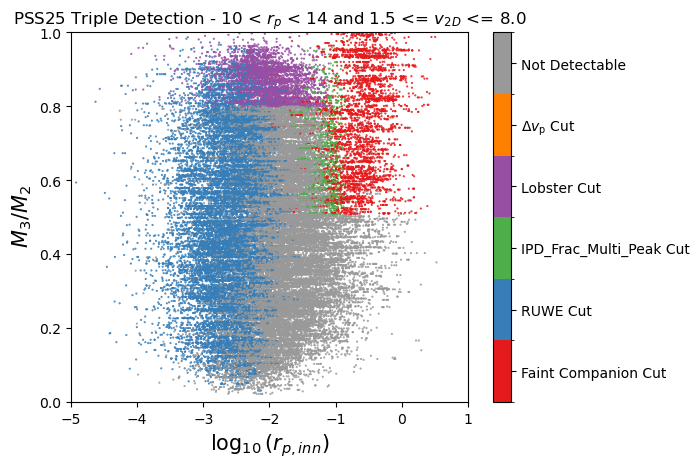}
    \caption{\citetalias{Pittordis_2025} Detectability of triples for a slice $\rp$ = 10 - 14.1 $\kau$ in the MOND regime. Axes, colour coding and panels as Figure \ref{fig:pss25 0.88-1.25}.} 
	\label{fig:pss25 10-14.1} 
\end{figure}

Detectability plots for an example $\rp$ bin in the MOND regime are shown in Figure \ref{fig:pss25 10-14.1}. A summary of the percentage of third stars detectable by the various methods in the MOND regime is provided in Table \ref{tab:pss25 5.0-20.0}. The detectability prospects in this regime are further reduced relative to the lower separation regimes, ranging from $\sim 52-66\%$. 

\begin{table}[htbp]
\centering
\caption{\citetalias{Pittordis_2025} third star detectability. Percentages of third stars detectable by various methods in selected $\vtilde$ bins. For simulated triples with outer projected separation 5.0 - 20.0 \kau, ``MOND regime".}
\label{tab:pss25 5.0-20.0}
\resizebox{\linewidth}{!}{%
\begin{tabular}{lrrr}
\toprule
Method & $0 < \tilde{v} < 0.8$ & $0.8 < \tilde{v} < 1.5$ & $1.5 < \tilde{v} < 8$ \\
\midrule
$\dvp$ & 0.0 & 0.0 & 0.0 \\
Faint Companions & 8.0 & 10.6 & 6.3 \\
RUWE & 40.0 & 32.8 & 37.9 \\
IPD\_Frac\_Multi\_Peak & 3.4 & 4.2 & 2.1 \\
Lobster & 14.6 & 13.3 & 5.7 \\
Not detectable & 34.1 & 39.1 & 48.0 \\
\bottomrule
\end{tabular}%
}
\end{table}

Overall, across all $\rp$ and $\vtilde$ bins, third star detectability using \citetalias{Pittordis_2025} data cuts is $\sim63\%$, leaving a residual not detectable $\sim37\%$. In the $0.8 < \vtilde \leq 1.5$ bin, which is most sensitive to MOND, $\sim35-39\%$ of simulated triples evade detection. 

\begin{figure} 
	\includegraphics[width=\linewidth]{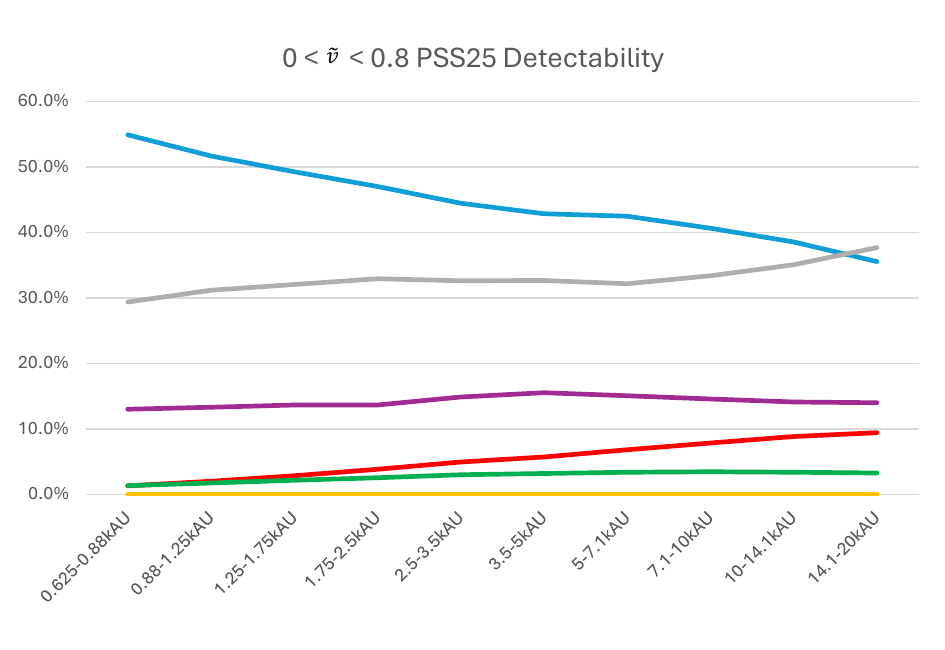}
    \includegraphics[width=\linewidth]{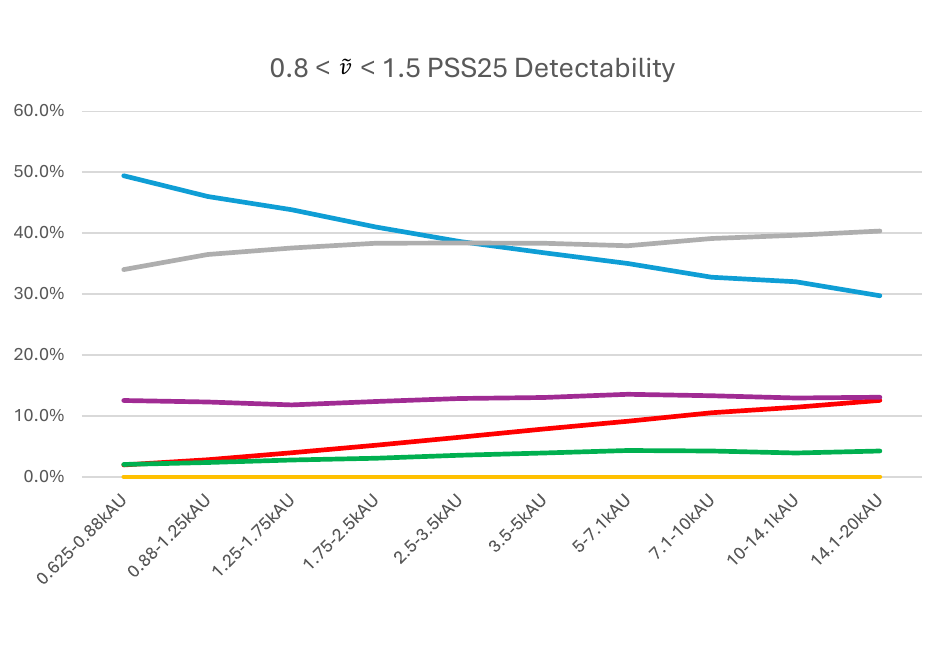}
    \includegraphics[width=\linewidth]{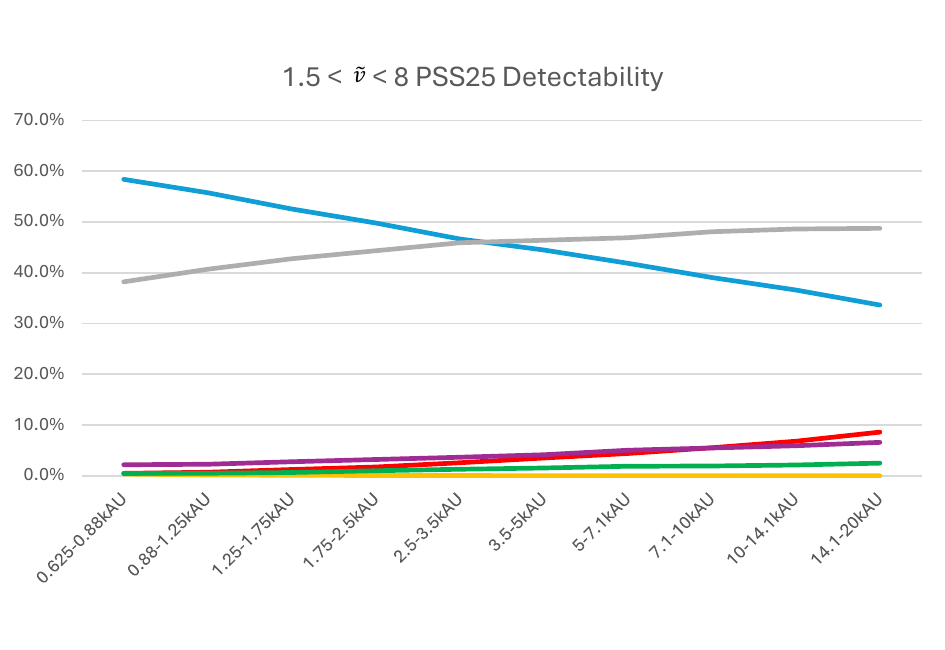}
    \caption{\citetalias{Pittordis_2025} triples detectability \% (y axis) trend with $\rp$ (x axis). Orange = $\dvp$ cut, Red = Faint companions cut, Blue = RUWE cut, Green = {\tt ipd\_frac\_multi\_peak} cut, Purple = Lobster cut, Grey = Not detectable.}
	\label{fig: PSS25 detect trend} 
\end{figure}

The effectiveness of the various data cuts against outer orbit separation is illustrated in Figure \ref{fig: PSS25 detect trend}, which clearly shows the decline of RUWE detection with increasing $\rp$ partially offset by an improvement in the faint companions cut detection rate.

\begin{figure} 
	\includegraphics[width=\linewidth]{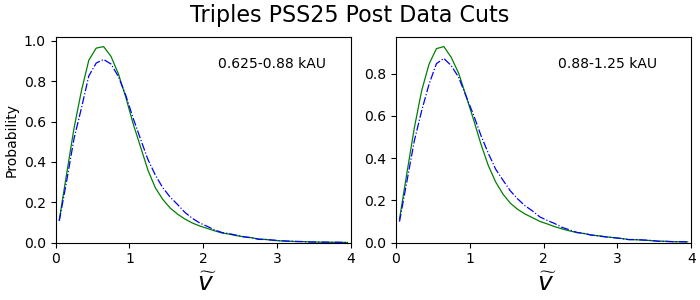}
    \includegraphics[width=\linewidth]{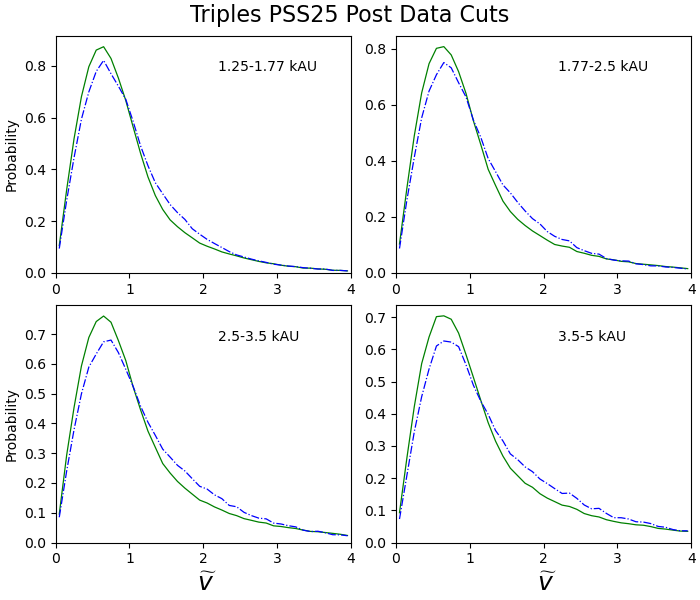}
    \includegraphics[width=\linewidth]{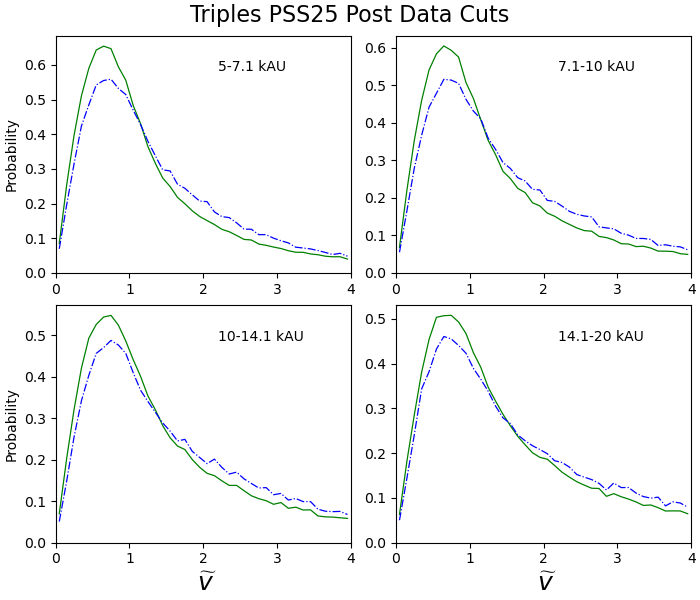}
    \caption{Distributions of $\vtilde$ for triples: all model triples (solid green) and those surviving \citetalias{Pittordis_2025} data cuts (dashed blue). Each panel shows an $\rp$ slice as shown in the legend at upper right.}
	\label{fig:pss25 vtilde} 
\end{figure}

Figure \ref{fig:pss25 vtilde} gives $\vtilde$ histograms for the entire simulated triple population (solid green) and the residual non detectable triples (dashed blue). In contrast to the long term detectability modelling in Section \ref{sec:lt}, the undetectable triples in \citetalias{Pittordis_2025} are somewhat ``faster" than the whole triple population. This reflects their wide spread of $M_3/M_2$ (hence also $f_{pb}$) values, a significant number of relatively short period systems evading detection absent speckle and coronographic imaging and the shorter time baseline of the RUWE astrometry. 

\subsection{WBT Extended to 0.625 $\kau$ Separations}
\label{sec: pss25 wbt}

Extending the analysis to lower separations in this work was motivated by the desire to examine claims that the WBT should be extended well into the Newtonian regime (e.g. \citet{Hernandez_CA_2024}). One question that arose was whether the statistical fits of the Newtonian and MOND models with \GAIA data converge at low $\rp$ where the gravity theory predictions should be identical. 

We repeated the \citetalias{Pittordis_2025} fitting procedure (fitting the post-cuts \GAIA data histograms with a variable mix of binary + triple + flyby + chance-projection populations, in both Newton and MOND gravity) with two changes: the first change is the addition of two smaller-separation bins down to 0.625 kAU. The second change was a small refinement to the upper-bound on outer-orbit eccentricity used for numerical stability; in \citetalias{Pittordis_2025}, an upper bound $\hat{e}_{out} < 0.975$ was applied and larger values were not generated. Here, random eccentricity picks up to 1.0 were generated, and values above 0.975 were replaced with a cap of 0.975.

\begin{figure}
	\includegraphics[width = \linewidth]{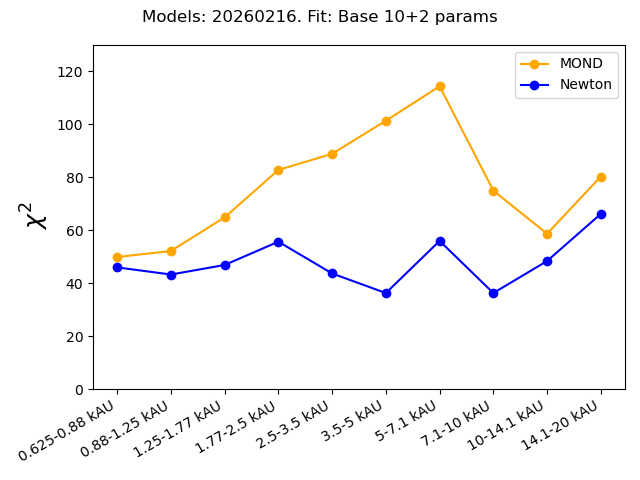}
    \caption {Statistical fit $\chi^2$ values for individual $r_p$ bins (x-axis) for Newtonian and MOND models in \citetalias{Pittordis_2025} with additional separation $\rp$ bins 0.625 - 0.88 and 0.88 - 1.25 kAU.} 
    \label{fig:fit}
\end{figure}

The fitting results from the 18,635 candidate binaries in the chosen $\rp$ range are shown in Figure \ref{fig:fit}. The models essentially converge in the smallest $r_p$ bin. A slight difference between the models is to be expected, even in the 0.625 - 0.88 $\kau$ bin, as 1 \% of the model binaries in that bin have an apocentre separation above 3.8 $\kau$, where the MOND velocity boost effect vs Newtonian gravity is 6 percent. The characteristics of the remainder of Figure \ref{fig:fit} are very similar to the equivalent Figure 11 in \citetalias{Pittordis_2025}. 

For Newtonian gravity, the best-fit $f_{trip}$, as defined in \citetalias{Pittordis_2025} by Triples / (Binaries + Triples), is $f_{trip} = 0.179$ for the post-cuts sample, close to the 0.185 in \citetalias{Pittordis_2025}. The triple detectability analysis of Section \ref{sec: pss25 det} implies a pre-cuts triple fraction of 0.373. That figure, the same as that derived by \citetalias{Pittordis_2025}, appears reasonable relative to survey data; see the discussion in Section 4.3 of \citetalias{Pittordis_2025}. Figure \ref{fig: PSS25 detect trend} indicates a moderately increasing detectability as $\rp$ decreases, which explains the small change in the post data cuts triple fraction fitting results. The fitted number of fly-bys in the 7.1 - 10 $\kau$ $\rp$ bin was 21.2 in this analysis vs. 17.9 in \citetalias{Pittordis_2025}. The difference is not significant.

A strong statistical preference for Newtonian gravity over the chosen MOND model remains. The total $\chi^2$ being 479 for Newton and 769 for MOND, i.e. a difference in $\Delta \chi^2$ of 290. This is essentially the same difference as reported in \citetalias{Pittordis_2025} and it remains, formally, extremely significant.

The rationale for not extending to below 0.625 $\kau$ was given in Section \ref{sec:diff_PSS25}. The merits of using just the lowest separation bin to fit the fraction of triples, $f_{trip}$, instead of fitting across all bins, as above, will be examined in Section \ref{sec:hern}. 

\section{Triple Systems Impact in Hernandez 2023} 
\label{sec:hern} 
In this section we model the impact of undetected triples in the analysis of \citetalias{Hernandez_2023}, which attempted to obtain a high-purity sample of binaries. Hence the author confined his main sample to a heliocentric distance of 125 pc. That improved the effectiveness of faint companions detection and, in particular, the RUWE data cut. The smaller distance limit means that inner orbit angular separations are larger and the stars are brighter, decreasing proper motion noise. The price paid for the distance limit was a final sample size of just 450 candidate wide binaries. Post data cuts, the sample was assumed to be a ``very pure" ensemble of wide binaries.

The main results of the \citetalias{Hernandez_2023} WBT are shown in Figure 8 of that work. It plotted 1D relative velocities vs 2D plane of sky separation. Below 0.01 pc (2.06 $\kau$) separation the 1D velocities appear to broadly conform with Newtonian separation scaling expectations, albeit there is an offset due to mean measured values being compared with an RMS datum line. Mean values are preferable because RMS values are prone to outlier induced bias when dealing with small samples. At wider separations 0.01 - 0.06 pc ($\sim 2 - 12 \kau$), the mean velocities are in excess of that expected for Newtonian gravity binary systems, with the excess increasing with separation. This was interpreted by \citetalias{Hernandez_2023} as a deviation from Newtonian gravity in a manner consistent with MOND.

The remainder of this section performs a detectability analysis analogous to that of Section \ref{sec: pss25 det} to estimate what fraction of triples would be expected to survive the data cuts employed and then to estimate the impact of those residual triples on the WBT.

\subsection{Triple Systems Detection}
\label{hern: det}
The triples model described in Section \ref{sec:triple_model} was used, with a maximum 125 pc heliocentric distance. The cuts on the simulated triples were altered to simulate those actually used by \citetalias{Hernandez_2023} on the \GAIA data, as follows:
\begin{itemize} 
\item[1)] Systems were removed that contained a visible third star. This was simulated using the same basis as employed for the faint companions cut of \citetalias{Pittordis_2025}. Hence simulated systems where the third star had $G<20$, a contrast of $\Delta G < 4$ and the close binary angular separation > 0.5 arcsec were removed.
\item[2)] The RUWE > 1.2 cut, as also employed by \citetalias{Pittordis_2025}, was simulated. 
\item[3)] A radial velocity cut $\Delta RV > 4 \kms$ was utilised. In order to model its impact realistically, radial velocity measurement errors were included in the simulations, based on the \GAIA RV precision reported by \citet{Katz_2023}, i.e. $\sigma_{RV} = 1.3 \kms$ for $G_{RVS} = 12$ $(G \sim 13)$. 
\item[4)] A colour magnitude diagram (``CMD") cut removing any samples that fall outside of the region of $M_G$ magnitude with a width 0.6 magnitudes above the datum line connecting the points (0.7, 4.7) and (2.2, 9.7) in ($M_G$, $(B_P-R_P)$) in the colour, absolute magnitude plane. This cut has two effects.

Firstly, the limits on $M_G$ constrain star masses. Using equation 1 of \citetalias{Hernandez_2023} and including a correction of adding 0.05 $\msun$ to any results below 0.7 $\msun$, as described in Section 3 of that work, resulted in a mass range for stars 1 and 2 of 0.5 - 1.1 $\msun$. This mass range was not included as an explicit data cut but was incorporated as lower and upper limits on the triples model mass distribution. 

The second impact, and the key purpose of this data cut, was to limit the number of unresolved but luminous close binaries contaminating the sample. It has similar motivations to the Lobster cut of \citetalias{Pittordis_2025}, which was based on the work of \citet{Hartman_2022}, but with an important difference. Unlike the Lobster cut, the luminosities of each of a given pair of stars are not directly compared to each other to identify an over-luminosity. Hence a pair of stars could be separated by a very small magnitude difference, with one star in and the other just outside of the allowed CMD region, and the system would be eliminated. Conversely, a pair of stars could be separated by just under 0.6 magnitudes and survive the CMD cut if both are just within the defined region. 

A pragmatic, but likely optimistic, approach was taken to simulating this cut by firstly assuming that differences in a binary's star masses could be accounted for by equalising their $(B_P-R_P)$ by moving their positions on the CMD parallel to the specified datum line, leaving just a mass corrected difference in magnitude. It was further assumed that the magnitude midline of the region represents a pure binary population and so absolute differences of 0.3 magnitudes or greater from that midline, falling outside of the region, are close binaries in a triple system that are eliminated by the cut. That magnitude difference corresponds to a mass ratio $M_3/M_2 > 0.72$. Simulated systems with greater mass ratios were removed.   
\item[5)] Finally, the fastest 3\%, by $\dvp$, of systems were removed from each separation bin. This cut applies to the total population of binaries + triples and so removes some binaries, especially in the lower $\rp$ bins where triples have a less extended $\vtilde$ tail. A simulated mixed population of binaries and triples was produced assuming the pre-cuts $f_{trip} = 0.373$ from Section \ref{sec: pss25 wbt} and the detectability figures from the prior four data cuts above, for each $\rp$ bin. Only the simulated triples that survived those prior cuts were left in the population. Histograms of the mixed population's projected velocities were then produced, and the final data cut excluded any systems, binary or triple, with $\dvp$ greater than the 97th percentile for each $\rp$ bin.  
\end{itemize}

\begin{figure} 
	\includegraphics[width=\linewidth]{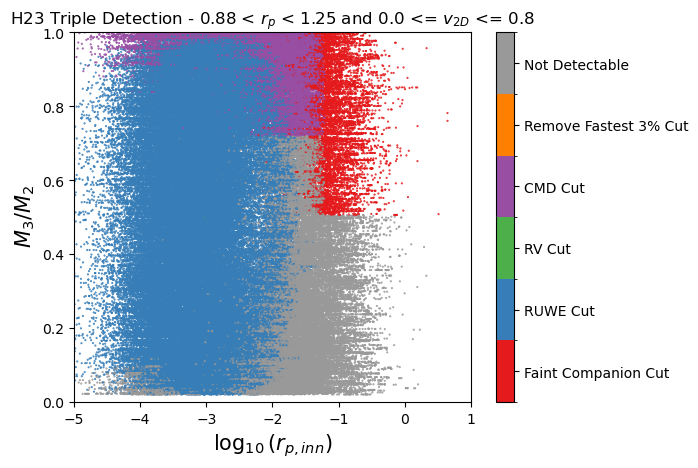}
    \includegraphics[width=\linewidth]{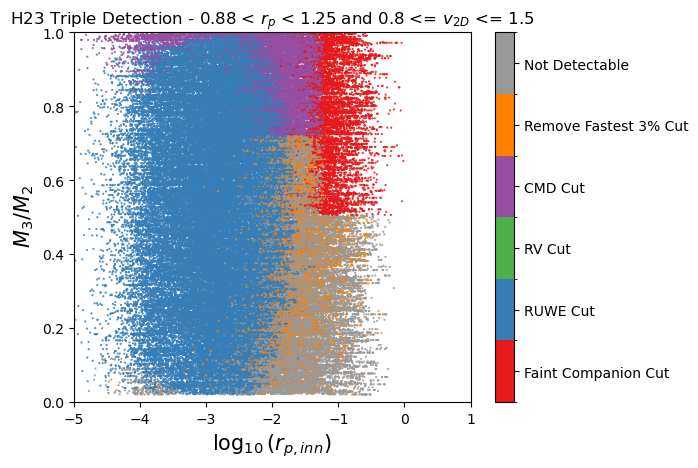}
    \includegraphics[width=\linewidth]{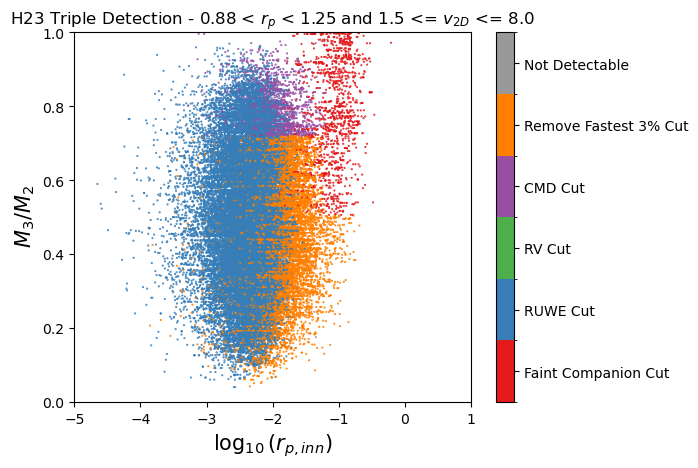}
    \caption{\citetalias{Hernandez_2023} Detectability of triples as a function of inner orbit projected separation (x axis) and mass ratio (y axis) for a slice $\rp$ = 0.88 - 1.25 $\kau$ in the Newtonian regime. Points are colour coded for detectability by various methods: Red = Faint companion cut, Blue = RUWE cut, Green = RV cut, Purple = CMD cut, Orange = Fastest 3\% cut and Grey = Not detectable.} 
	\label{fig:hern 0.88-1.25} 
\end{figure}

Detectability plots for an example $\rp$ bin in the Newtonian regime are shown in Figure \ref{fig:hern 0.88-1.25}. The plots show wider RUWE (blue) and faint companions (red) detectability regions than in the equivalent Figure \ref{fig:pss25 0.88-1.25}, which reflects the closer 125 pc vs 300 pc sample distance limit. In particular RUWE detection success is 15 - 20\% higher than for the \citetalias{Pittordis_2025} assessment. The Lobster cut (purple) also extends further down to $M_3/M_2 > 0.72$ instead of $>0.8$. The RV cut has minimal impact and is solely due to the inclusion of RV noise in the simulation, which also removes 1.5 - 1.8 \% of simulated binary systems. Absent noise, the RV cut would make no detections, and so it is not an effective triples removal cut. 

The gaps in detectability (grey) are a function of the final cut to remove the fastest 3\% (orange) of the blended binary and triple population in each $\rp$ bin. The latter has no impact on the slowest $\vtilde$ bin in the top panel, a modest impact on the $0.8 < \vtilde \leq 1.5$ bin in the middle panel and completely removes all triples in the fastest $1.5 < \vtilde \leq 8.0$ bin in the bottom panel. This is a result of there being relatively few triples having $\vtilde > 1.5$ in the Newtonian regime. Additionally, $\sim1\%$ of the binary part of the simulated population in the Newtonian regime is also removed as a consequence of the fastest 3\% cut. Due to the $f_{pb}$ factor suppressing inner-orbit velocities, at small $\rp$ the difference between binary and triple $\vtilde$ distributions is relatively small.

A summary of the percentage of third stars detectable by the various data cuts in the Newtonian regime is provided in Table \ref{tab:hern 0.625-1.25}. The detectability in this regime ranges from $\sim 85-100\%$, depending on $\vtilde$ bin.

\begin{table}[htbp]
\centering
\caption{\citetalias{Hernandez_2023} third star detectability. Percentages of third stars detectable by various methods in selected $\vtilde$ bins. For simulated triples with outer projected separation 0.625 - 1.25 \kau, ``Newtonian regime".}
\label{tab:hern 0.625-1.25}
\resizebox{\linewidth}{!}{%
\begin{tabular}{lrrr}
\toprule
Method & $0 < \tilde{v} < 0.8$ & $0.8 < \tilde{v} < 1.5$ & $1.5 < \tilde{v} < 8$ \\
\midrule
Faint Companions & 3.9 & 5.9 & 3.0 \\
RUWE & 69.5 & 63.3 & 75.1 \\
RV & 0.6 & 0.7 & 0.7 \\
CMD & 8.8 & 9.5 & 3.0 \\
Remove fastest 3\% & 0.0 & 5.6 & 18.1 \\
Not detectable & 17.2 & 15.1 & 0.0 \\
\bottomrule
\end{tabular}%
}
\end{table}

\begin{figure} 
	\includegraphics[width=\linewidth]{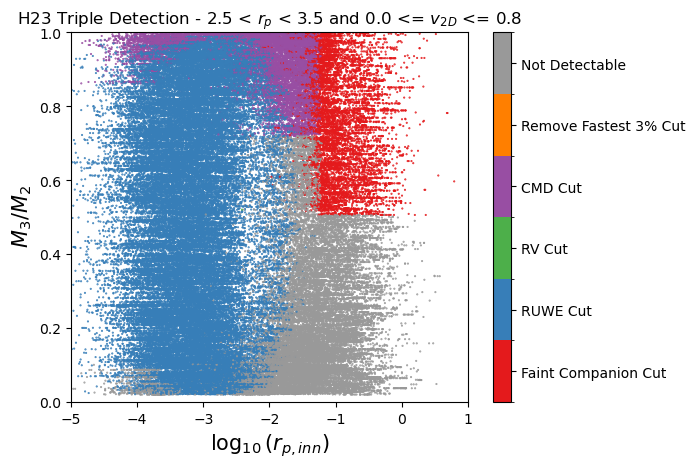}
    \includegraphics[width=\linewidth]{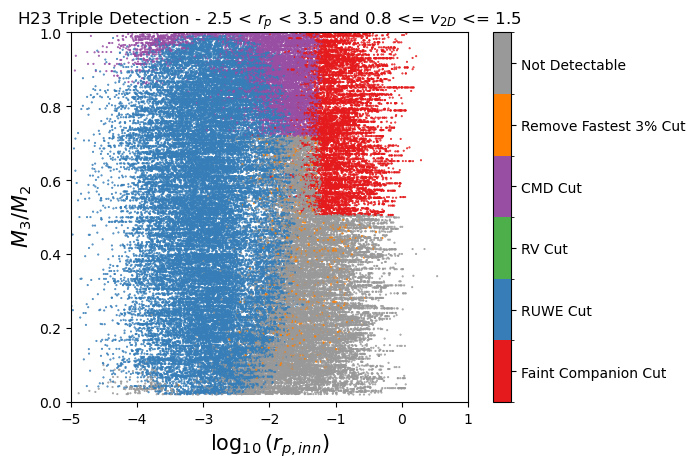}
    \includegraphics[width=\linewidth]{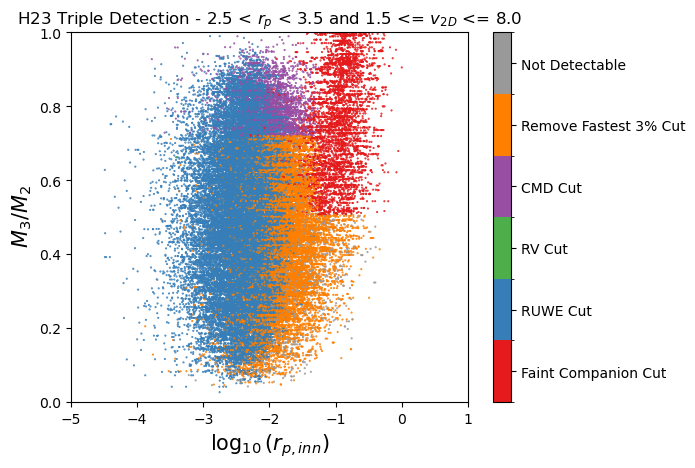}
    \caption{\citetalias{Hernandez_2023} Detectability of triples for a slice $\rp$ = 2.5 - 3.5 $\kau$ in the Transition regime. Axes, colour coding and panels as Figure \ref{fig:hern 0.88-1.25}.} 
	\label{fig:hern 2.5-3.5} 
\end{figure}

Detectability plots for an example $\rp$ bin in the Transition regime are shown in Figure \ref{fig:hern 2.5-3.5}. The wider separations in the Transition vs. the Newtonian regime produce more triples with $\vtilde > 1.5$ and so most of the fastest 3\% cut impacts that bin, with just a modest number of detections in the $0.8 < \vtilde \leq 1.5$ bin. 0.2\% of simulated binaries are removed by the fastest 3\% cut in this regime. The other trends of a RUWE decline partially offset by an improvement in faint companions detections are similar to those discussed in Section \ref{sec: pss25 det}.

A summary of the percentage of third stars detectable by the various data cuts in the Transition regime is provided in Table \ref{tab:hern 1.25-5.0}. Simulated detectability in this regime ranges from $\sim 76-98\%$.  

\begin{table}[htbp]
\centering
\caption{\citetalias{Hernandez_2023} third star detectability. Percentages of third stars detectable by various methods in selected $\vtilde$ bins. For simulated triples with outer projected separation 1.25 - 5.0 \kau, ``Transition regime".}
\label{tab:hern 1.25-5.0}
\resizebox{\linewidth}{!}{%
\begin{tabular}{lrrr}
\toprule
Method & $0 < \tilde{v} < 0.8$ & $0.8 < \tilde{v} < 1.5$ & $1.5 < \tilde{v} < 8$ \\
\midrule
Faint Companions & 7.0 & 10.4 & 7.0 \\
RUWE & 61.0 & 53.1 & 64.7 \\
RV & 0.6 & 0.7 & 0.7 \\
CMD & 9.8 & 9.8 & 4.0 \\
Remove fastest 3\% & 0.0 & 2.5 & 21.2 \\
Not detectable & 21.6 & 23.5 & 2.3 \\
\bottomrule
\end{tabular}%
}
\end{table}

\begin{figure} 
	\includegraphics[width=\linewidth]{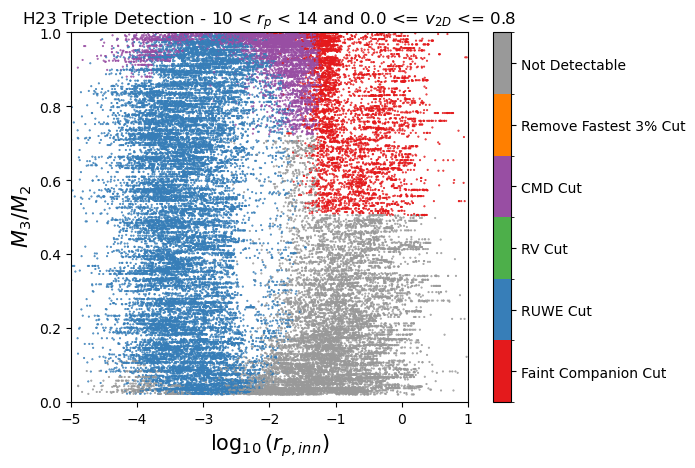}
    \includegraphics[width=\linewidth]{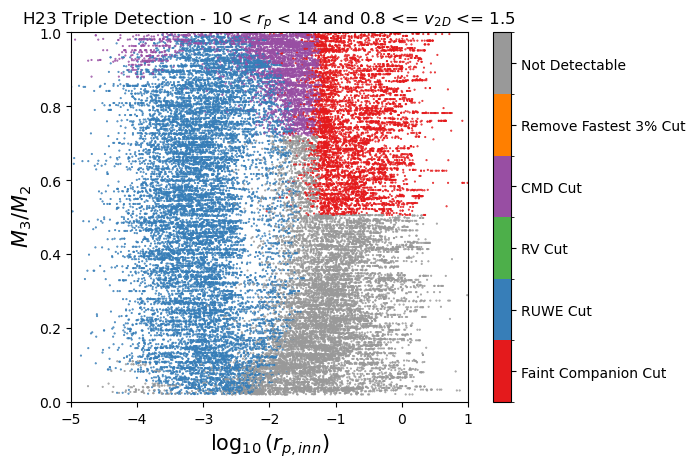}
    \includegraphics[width=\linewidth]{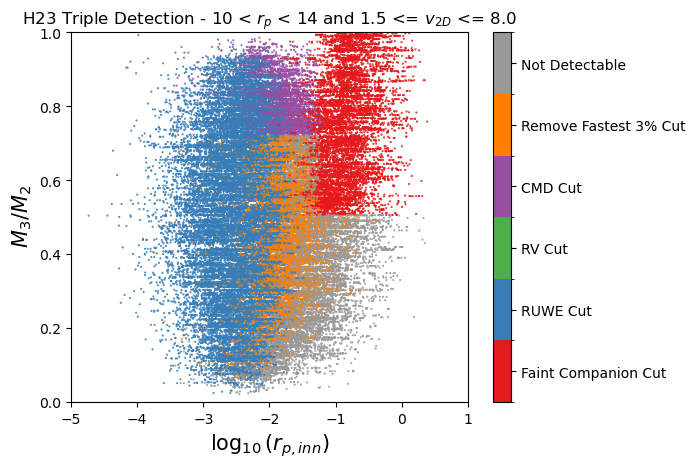}
    \caption{\citetalias{Hernandez_2023} Detectability of triples for a slice $\rp$ = 10 - 14.1 $\kau$ in the MOND regime. Axes, colour coding and panels as Figure \ref{fig:hern 0.88-1.25}.} 
	\label{fig:hern 10-14.1} 
\end{figure}

Detectability plots for an example $\rp$ bin in the MOND regime are shown in Figure \ref{fig:hern 10-14.1}. At these wider separations all of the fastest 3\% cut impacts triples with $\vtilde > 1.5$ and no simulated binaries are removed by the fastest 3\% cut in this regime. 
 
A summary of the percentage of third stars detectable by the various methods in the MOND regime is provided in Table \ref{tab:hern 5.0-20.0}. The detectability prospects in this regime are further reduced relative to the lower separation regimes, ranging from $\sim 69-85\%$. 

\begin{table}[htbp]
\centering
\caption{\citetalias{Hernandez_2023} third star detectability. Percentages of third stars detectable by various methods in selected $\vtilde$ bins. For simulated triples with outer projected separation 5.0 - 20.0 \kau, ``MOND regime".}
\label{tab:hern 5.0-20.0}
\resizebox{\linewidth}{!}{%
\begin{tabular}{lrrr}
\toprule
Method & $0 < \tilde{v} < 0.8$ & $0.8 < \tilde{v} < 1.5$ & $1.5 < \tilde{v} < 8$ \\
\midrule
Faint Companions & 9.8 & 15.1 & 13.7 \\
RUWE & 53.0 & 43.0 & 50.0 \\
RV & 0.6 & 0.7 & 0.8 \\
CMD & 10.4 & 10.1 & 5.8 \\
Remove fastest 3\% & 0.0 & 0.0 & 14.5 \\
Not detectable & 26.1 & 31.0 & 15.1 \\
\bottomrule
\end{tabular}%
}
\end{table}

Overall, across all $\rp$ and $\vtilde$ bins, third star detectability prior to the final cut (removal of the fastest 3\%) is $\sim77\%$. After the removal of the fastest 3\%, detectability increases to $\sim82\%$, leaving a residual not detectable $\sim18\%$. 

Taking account of the data cuts impact on both binary and triple systems and the assumed raw $f_{trip}$ before data cuts of 0.373 results in an estimated $\sim 10\%$ undetected triples contamination in the wide ``binary" sample.

\subsection{Assessment of residual triples impact on the WBT}

\subsubsection{Triple contamination impact - a toy model}
\label{sec: toy model}
Assuming a binary with a mass of 1.56 $\msun$, which was the mean of the \citetalias{Hernandez_2023} sample, a deep MOND regime separation of 20 $\kau$ and a circular orbit gives a Newtonian differential velocity of $\dvp$ = 0.263 $\kms$. The mean of the velocity boost vs Newtonian gravity in the deep MOND regime claimed by those works invoking a MOND signal and cited in Section \ref{sec:intro} is $\sim20\%$. Assuming that the claimed velocity boost is due to undetected triple system contamination and that, on average, triple inner orbit velocities add in quadrature with the outer orbit velocities yields an implied inner orbit perturbation of 0.175 $\kms$. Compared to the maximum inner orbit velocity perturbation of 3.2 $\kms$ calculated in Section 3.3.1 of \citet{Pittordis_2025} it is clear that such a perturbation is possible. We now also assume that the triple system contamination is the same for all outer orbit separations, which is implicitly the basis of those authors (e.g. \citet{Chae_2023}) who fit $f_{trip}$ in a ``Newtonian" bin and apply that to the entire separation range. In the smallest 0.625 - 0.88 $\kau$ bin analysed in this work the Newtonian binary orbit velocity $\dvp$ = 1.365 $\kms$. Adding the inner orbit 0.175 $\kms$ perturbation in quadrature results in an apparent velocity boost of the binary of just 0.8\% vs. Newtonian gravity in that bin. \citetalias{Hernandez_2023} as well as other authors (e.g. \citet{Chae_2024b}) sample down to 0.2 $\kau$ separations in order to attempt a deep Newtonian fit. A system in a deep Newtonian bin centred on 0.3 $\kau$ has an apparent velocity boost of the binary of just 0.3\% due to the inner orbit perturbation in the toy model. 

Hence a hypothetical triple contamination that mimics a MOND 20\% boost at high separations is close to undetectable in the low separation, deep Newtonian, regime. That regime, while being a theoretically desirable one because Newtonian and MOND predictions for binaries are nearly identical, also suffers from very low sensitivity to $f_{trip}$. The method of \citetalias{Pittordis_2025} and Section \ref{sec: pss25 wbt},  which fits $f_{trip}$ from the entire $\rp$  and $\vtilde$ range, should give much more robust constraints on $f_{trip}$.

\subsubsection{Residual Triples Impact on \citetalias{Hernandez_2023} WBT}

\begin{figure} 
	\includegraphics[width=\linewidth]{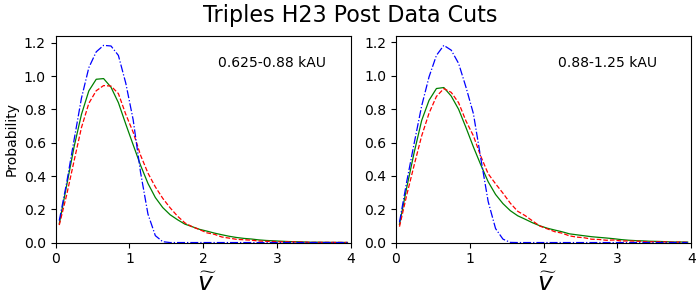}
    \includegraphics[width=\linewidth]{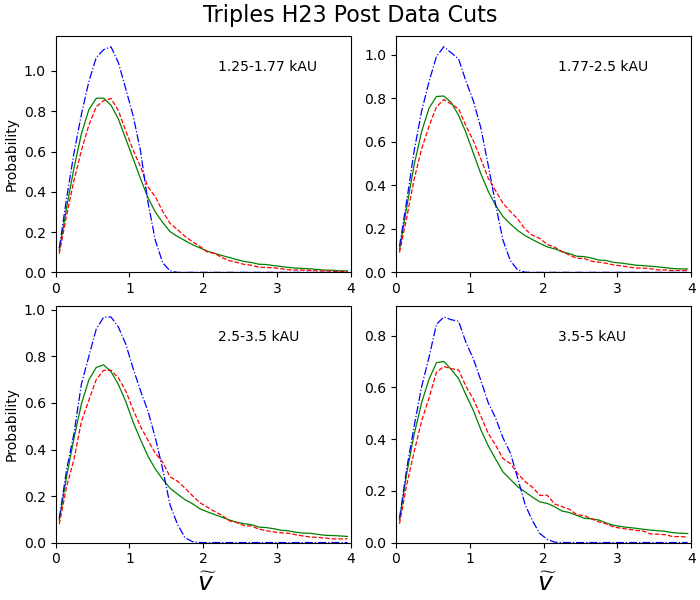}
    \includegraphics[width=\linewidth]{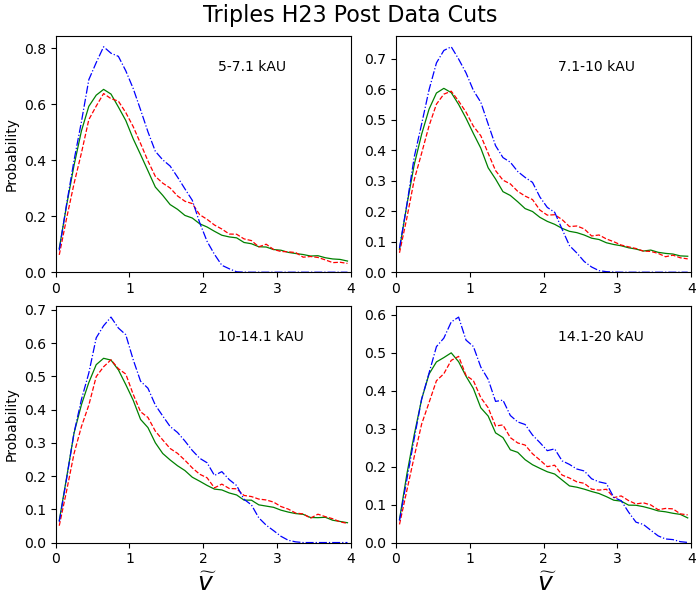}
    \caption{Distributions of $\vtilde$ for triples: all model triples (solid green), those surviving \citetalias{Hernandez_2023} data cuts except for the final removal of the fastest 3\% of the sample (dashed red) and those surviving all the \citetalias{Hernandez_2023} data cuts (dot-dashed blue). Each panel shows an $\rp$ slice as shown in the legend at upper right.}
	\label{fig:hern vtilde} 
\end{figure}

Figure \ref{fig:hern vtilde} shows $\vtilde$ histograms for simulated triple systems before (solid green) and after (dot-dashed blue) the simulated \citetalias{Hernandez_2023} data cuts. An interim case (dashed red) including all data cuts except the final removal of the fastest 3\% cuts is included to illustrate the significant truncation of the high $\vtilde$ tail by that final cut. Below $\sim 2 \kau$ the post data cut histograms do not extend above $\vtilde = 1.5$ and so, superficially, appear to be similar to binaries. Note that the 3\% cut applies to all systems, binaries + triples, and therefore removes considerably more than 3\% of the simulated triples.

\begin{figure} 
	  \includegraphics[width=\linewidth]{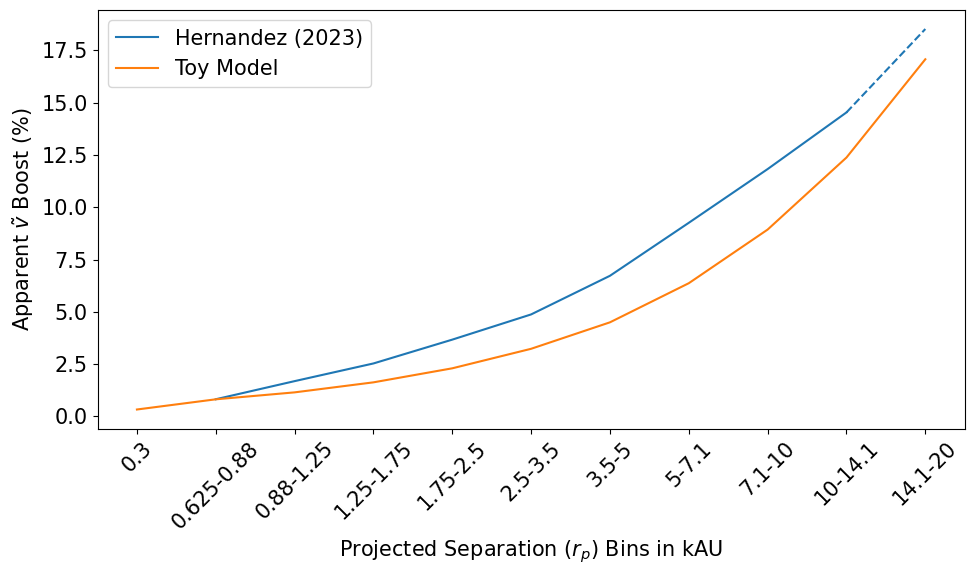}
    \caption{Apparent $\vtilde$ boost \% increase due to triples contamination vs Newtonian binaries. Blue = boost due to assessed triples contamination in \citetalias{Hernandez_2023}, Orange = boost assuming the toy model triple contamination calculations of Section \ref{sec: toy model}.}    
	\label{fig:gravity boost} 
\end{figure}

A simulated blend of residual binaries combined with the residual undetectable 18\% of triples post all data cuts, assuming a raw $f_{trip} = 0.373$ as before, was created. The blend had a post data cuts $f_{trip} = 0.097$. The mean values of the blended population $\vtilde$ were compared with the mean $\vtilde$ for binaries pre data cuts for each bin to determine the apparent $\vtilde$ boost due to triple contaminants. The results are shown (blue) in Figure \ref{fig:gravity boost} alongside the toy model calculated values (orange). The final 14.1-20 $\kau$ $\rp$ bin illustrated throughout this work has been shown as an extension (dashed blue) to the \citetalias{Hernandez_2023} (solid blue) line as the latter's samples all have $\rp \leq 12 \kau$.    

The toy model appears to slightly undershoot the $\vtilde$ boost of the modelled triples contamination in \citetalias{Hernandez_2023}. It is over simplified in several ways, most notably in assuming circular rather than eccentric orbits. Nevertheless, it gives a similar indicative trend shape to the main analysis and its $\vtilde$ boost of 0.8 \% in the 0.625 - 0.88 $\kau$ bin coincides with the simulated undetected triples boost from our study of \citetalias{Hernandez_2023}. The toy model 0.3 \% boost at a notional deep Newtonian 0.3 $\kau$ mid point bin is probably close to the figure that would have been derived from a detectability analysis of \citetalias{Hernandez_2023} at those separations. However, we reiterate our concerns expressed in Section \ref{sec:triple_model} about using data with $\rp < 0.625 \kau$. 

For large separations the undetected triples in \citetalias{Hernandez_2023} appear to qualitatively mimic a MOND signal quite well. The models both asymptotically approach zero $\vtilde$ boost in the low separation Newtonian regime, as expected. 

\begin{figure} 
	  \includegraphics[width=\linewidth]{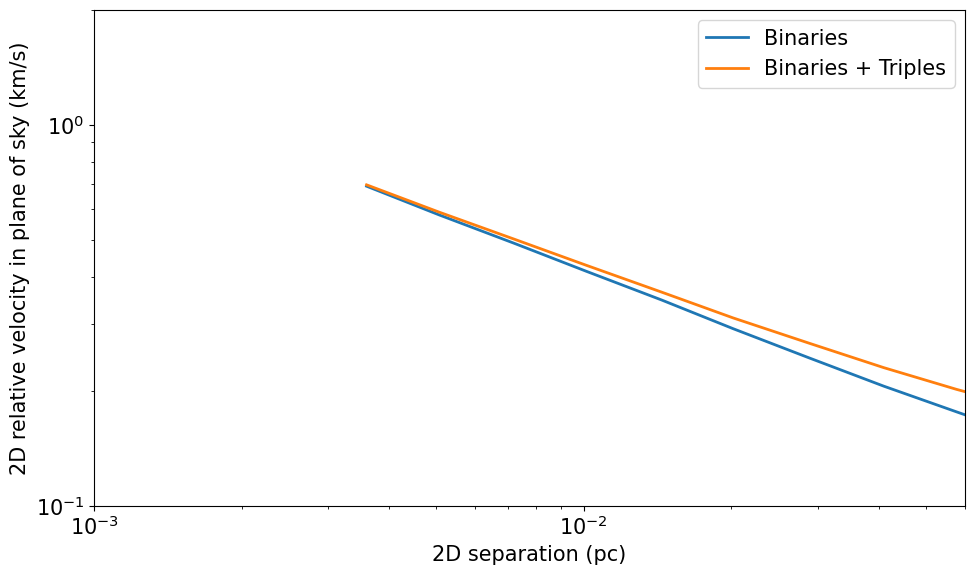}
    \caption{2D Relative Velocity (y axis) vs 2D separation (pc) (x axis) plot analogous to Figure 8 of \citetalias{Hernandez_2023}. Blue = Newtonian binaries, Orange = Newtonian binaries plus the triples contamination estimated to be contained in \citetalias{Hernandez_2023}.}    
	\label{fig:hern wbt analog} 
\end{figure}

Figure \ref{fig:hern wbt analog} provides an analogous plot to Figure 8 of \citetalias{Hernandez_2023} using the 2D relative velocities from this study. The datum (blue) line comprises simulated Newtonian binaries and has the expected -0.5 slope. The mixed population of simulated binaries plus the estimated triples contamination in \citetalias{Hernandez_2023} (orange) shows an uplift at higher separations relative to the binary datum as per Figure 8 of \citetalias{Hernandez_2023}. The latter may also include the impact of line of sight contaminants, which become more significant at high separations (see Figure \ref{fig:fracs_vs_vtilde}), but which are not included in Figure \ref{fig:hern wbt analog}. The x axis limits have been deliberately set to the same values as the \citetalias{Hernandez_2023} Figure 8 to emphasise that this study did not extend below separations of 0.625 $\kau$. Below $\sim2 \kau$ (0.01 pc) the small velocity boosts of $< 4 \%$ predicted from the triples contamination analysis are very difficult to detect on a log scale and cannot be seen at all at the lowest, 0.625 $\kau$, separation studied.
\newpage

\section{Caveats and Limitations}
\label{sec:caveats}
One caveat is that we have only one fixed model for the underlying triple population in parameters such as semi-major axes, eccentricities and mass ratios, though these are based on observational estimates from recent studies such as \citet{Hwang_2022} and \citet{Offner_2023}. Such studies may have been incomplete due to their own detectability limitations. Further exploration of the triples model parameter space is deferred to future studies.    

Another limitation is that we have not included quadruple (2+2) systems in our modelling. Assuming a primordial 70 \% single and 30 \% binary systems for typical mass stars in WBT samples, as argued in Section 4.3 of \citetalias{Pittordis_2025}, and that wide triple and quadruple systems are the result of captures, results in a wide triples to quadruples ratio of about 4.7:1 pre data cuts. The detectability of quadruples would be higher than for triples because both close binaries would have to pass the relevant data cuts to survive into final samples. Hence quadruples are likely to constitute approximately 1/10 of the number of triples, or $\sim 2\%$ of final wide ``binary" samples. We leave the modelling of quadruple systems for future work. 

A limitation of the WBT fitting in Section \ref{sec: pss25 wbt} is that we use only a single MOND model. \citet{Pflamm-Altenburg_2025} claims that models based on effective one-body systems, such as ours, overestimate the MOND gravity boost in the transition regime due to the impact of the Galactic MOND external field effect. Our preliminary assessment, using the assumption of isotropic wide binary orbit orientations relative to the Galactic centre in our large sample and data from the above study, indicates that the mean gravity boosts of our MOND model are close to the corrected boosts quoted by \citet{Pflamm-Altenburg_2025} and so this does not appear to be a major concern. However, we plan to follow this up with further work.   

\section{Conclusions}
\label{sec:conc} 
Our updated assessment of long-term triple system detectability amongst wide binary samples indicates that $\sim 94\%$ of triples will be detectable with \GAIA full 10-yr mission astronomy and high precision Rubin direct imaging, combined with targeted follow up campaigns with high precision RV instruments, speckle imaging and coronagraphy. The most sensitive region to MOND of $0.8 < \vtilde \leq 1.5$ is expected to contain $5 - 7\%$ of undetectable triple systems and should be the key focus for follow-up observation campaigns. 

At 1.5 < $\vtilde$ < 3 the \citetalias{Pittordis_2025} model predicts that almost all observed systems should be triples (or possibly quadruples). The long-term detectability is near 95\% in this region and so this prediction is readily testable.

Triples detectability is not expected to be 100\% of the population, even in the long-term. Hence, it is important to account for triple system contaminants in any wide binary gravity tests. 

The triple systems surviving the \citetalias{Pittordis_2025} data cuts are simulated to be $\sim 37\%$ of the raw triple population, averaged across all separation bins. Triples detection rates should modestly decline with increased $\rp$ separation as reduced astrometric success is only partially offset by improved imaging detections. 

Extending the \citetalias{Pittordis_2025} analysis down to 0.625 $\kau$ has confirmed the convergence of our Newtonian and MOND models at high accelerations and our assessment of a significant statistical preference for Newtonian over MOND gravity.  

The assumed very pure binary sample of \citetalias{Hernandez_2023} is very likely to have contained triple system contaminants, based on our analysis of the data cuts employed, which indicates that $\sim 18\%$ of the raw triples population would have been undetectable. Simulation of the combined population of binaries and undetected triples ($\sim 10\%$ of the combined population) indicates that the undetected triples closely mimic a MOND gravity boost in the low acceleration regime. Conversely, triple systems are very hard to detect, with sub 1\% deviations relative to Newtonian binary velocities, in the high acceleration Newtonian regime. This also makes that regime problematic in terms of accurate $f_{trip}$ fitting, despite the theoretical desirability of attempting to do so.

We conclude that it is not possible to curate pure binary samples in the foreseeable future. The wide binary gravity test requires explicit modelling of the effectiveness of the data cuts employed to remove triple systems. Modelling of the surviving triple system kinematics should be incorporated into data fitting and $f_{trip}$ should be evaluated across a wide range of separation bins, and not just the high acceleration Newtonian regime, to achieve sufficient sensitivity.  

\section{Acknowledgements}

We thank Xavier Hernandez for several helpful and constructive discussions and emails and the MOND White Paper group for inviting William Sutherland and Paul Shepherd to participate in their workshop at the Lorentz Centre, Leiden University, on 1 - 5 September 2025 and for the many helpful discussions that resulted.

We thank Jan Pflamm-Altenberg for providing supplementary data in relation to the analysis of \citet{Pflamm-Altenburg_2025}.

We thank the following students of Queen Mary University of London: Dhruv Manchanda, who made significant contributions to the detectability code for the earlier \citetalias{Manchanda_2023} study that was built upon in this work, Asia Battaglia for her contributions to the development of that code and Kawsar Shirazul, who performed the simulation study underpinning the revised sensitivity to partial orbit astrometry referenced in Section \ref{sec:lt}.
	
We thank the \GAIA DPAC team for the exceptional quality of their data and their comprehensive documentation supporting it.

We used the Python packages Numpy, Scipy, Matplotlib, Lmfit, the coding platform Visual Studio Code and its AI Copilot (limited to coding suggestions), the Latex platform Overleaf and Google Gemini for assistance with the creation of the Latex Tables and formatting of selected Figures. 

	
%

\bibliographystyle{aa_url} 
\bibliography{Refs_SSP26} 
%
	

\label{lastpage}   

		
\end{document}